\documentclass[aps,prl,twocolumn,amsmath,amssymb,superscriptaddress,notitlepage,longbibliography,floatfix]{revtex4-2}
\usepackage[colorlinks=true,linkcolor=blue,anchorcolor=red,citecolor=blue, urlcolor=blue]{hyperref}
\usepackage{bm}
\usepackage{graphicx}
\usepackage{adjustbox}
\usepackage{color}
\usepackage{xcolor}
\usepackage{soul}
\usepackage{mathrsfs}
\usepackage{tikz}
\usetikzlibrary{patterns}
\usepackage{braket}

\newcommand{\tr}{\text{tr}}

\usepackage{amsthm}

\newcommand{\eqfig}[2]{\vcenter{\hbox{\includegraphics[height=#1]{#2}}}}

\newcommand{\rank}{\mathsf{rank}}

\begin{document}
\title{A Mixed-state Topological Invariant}

\author{Timothy H. Hsieh}
\affiliation{Perimeter Institute for Theoretical Physics, Waterloo, Ontario N2L 2Y5, Canada}
\author{Isaac H. Kim}
\affiliation{Department of Computer Science, University of California, Davis, CA 95616, USA}
\author{Shengqi Sang}
\affiliation{Perimeter Institute for Theoretical Physics, Waterloo, Ontario N2L 2Y5, Canada}
\affiliation{Department of Physics, Stanford University, Stanford, CA 94305, USA}
\author{Zijian Song}
\affiliation{Department of Physics and Astronomy, University of California, Davis, CA 95616, USA}
\affiliation{C. N. Yang Institute for Theoretical Physics and Department of Physics and Astronomy, Stony Brook University, Stony Brook, NY 11794, USA}

\begin{abstract}
We introduce a topological invariant that can characterize certain mixed state phases of matter. We prove its invariance under constant-depth quantum channels that are locally reversible on the input state. Local reversibility is also shown to be necessary for the invariance of this quantity.
\end{abstract}

\maketitle

Historically, quantum phases of matter concerned ground states of locally interacting Hamiltonians. However, recent studies suggested the possibility of extending this definition to systems that are at finite temperature~\cite{Hastings2011,Coser2019classificationof}, or more generally, subject to open system dynamics~\cite{diehl2008quantum,verstraete2009quantum,deGroot2022symmetryprotected,Ma2023,Fan2024,bao2023mixedstatetopologicalordererrorfield,Lee2023,ma2024topologicalphasesaveragesymmetries}. Unlike in ground states, the states appearing in this context are generally mixed, lying outside the conventional framework of quantum phases. The phases of matter that arise from mixed states are called \emph{mixed state phases of matter}. 

Unlike the conventional pure state phases, much less is known about mixed state phases. In fact, even the question of how to define a phase is not completely clear yet. According to the definition proposed in Ref.~\cite{Hastings2011,Coser2019classificationof}, two mixed states are in the same phase if they can be converted into each other via a constant-depth quantum channel. This is similar to the well-known circuit-based equivalence relation for pure states~\cite{Chen2010}, but instead allowing non-unitary processes. 

According to this definition, the following two states would be in the same phase: Kitaev's toric code~\cite{kitaev2003fault} followed by a complete dephasing, and the maximally mixed state. In Ref.~\cite{sang2024stabilitymixedstatequantumphases}, the authors showed that these two states can be mapped into each other via a constant-depth quantum channel. Thus, according to the definition of Ref.~\cite{Hastings2011,Coser2019classificationof}, they would be in the same phase.

However, from a different perspective, the two states appear to belong to different phases. The former can be viewed as a classical memory that encodes the information nonlocally, whereas the latter cannot have such an interpretation, making the two states qualitatively different. If we were to treat them as different phases, the definition in Ref.~\cite{Hastings2011,Coser2019classificationof} would need to change. But how?

A useful tool for answering this question would be a topological invariant for mixed state phases. A topological invariant is a quantity that remains as a constant within each phase, yet can attain a different value for different phases. By inspecting the conditions under which this quantity is invariant, we may be able to determine the precise definition of mixed state quantum phases. 

In the literature, various probes for studying mixed-state phases were proposed. Some of these probes use entanglement-based quantities~\cite{Lu2020,Fan2024,wang2024analogtopologicalentanglemententropy}, which necessarily return the same value for the two examples discussed above. As such, these probes cannot resolve the raised issue. One may instead use the topological entanglement entropy~\cite{kitaev2006topological,levin2006detecting}, but the spurious contribution to the topological entanglement entropy may make it difficult to arrive at a definite conclusion~\cite{Zou2016,Kim2023,levin2024physicalprooftopologicalentanglement}. Thus the main challenge lies in defining a probe that is a genuine topological invariant of the phase. In fact, this problem remains challenging even for the better studied pure-state phases; there were  quantities which were initially thought to be an invariant based on a physical argument~\cite{levin2006detecting,kitaev2006topological,Kim2022}, only to be discovered later that they are not~\cite{Zou2016,gass2024manybodysystemsspuriousmodular}. 

In this paper, we propose a different quantity to characterize mixed state phases. An attractive feature of this quantity is that one can formulate conditions under which it can be shown to be invariant or not. More precisely, our quantity is invariant under constant-depth channels that are \emph{locally reversible} on the input state~\cite{sang2025localreversibility}. Therefore, if we refine the definition of mixed state phases in Ref.~\cite{Hastings2011,Coser2019classificationof} by requiring local reversibility along the path, as proposed in Ref.~\cite{sang2025localreversibility}, our quantity is a topological invariant of mixed-state phases. (Related conclusions were reached in Refs.~\cite{zhang2024strongtoweakspontaneousbreaking1form,sang2025localreversibility}.) A sufficient condition for local reversibility is that the Markov length~\cite{sang2024stabilitymixedstatequantumphases} remains finite throughout the evolution. However, the Markov length can diverge even under an arbitrarily short local Lindbladian evolution~\cite{newsom2026instability,negari2026instability} (see also Ref.~\cite{chen2026markov}), so we take local reversibility itself as our assumption. On the other hand, if local reversibility is violated, we show this is no longer an invariant.

An immediate upshot of this new definition is that it allows us to reliably distinguish the aforementioned two phases: the dephased toric code and the maximally mixed state. For the dephased toric code, our quantity becomes $2$, whereas for the maximally mixed state, it becomes $1$ (up to a vanishingly small error in both cases). This is also consistent with the observation in Ref.~\cite{sang2024stabilitymixedstatequantumphases} in which the Markov length remained finite except at a critical point between the two phases. More broadly, our quantity is expected to be a useful tool to probe topological phases in the presence of decoherence, which would be inevitable in any realistic experiments. 
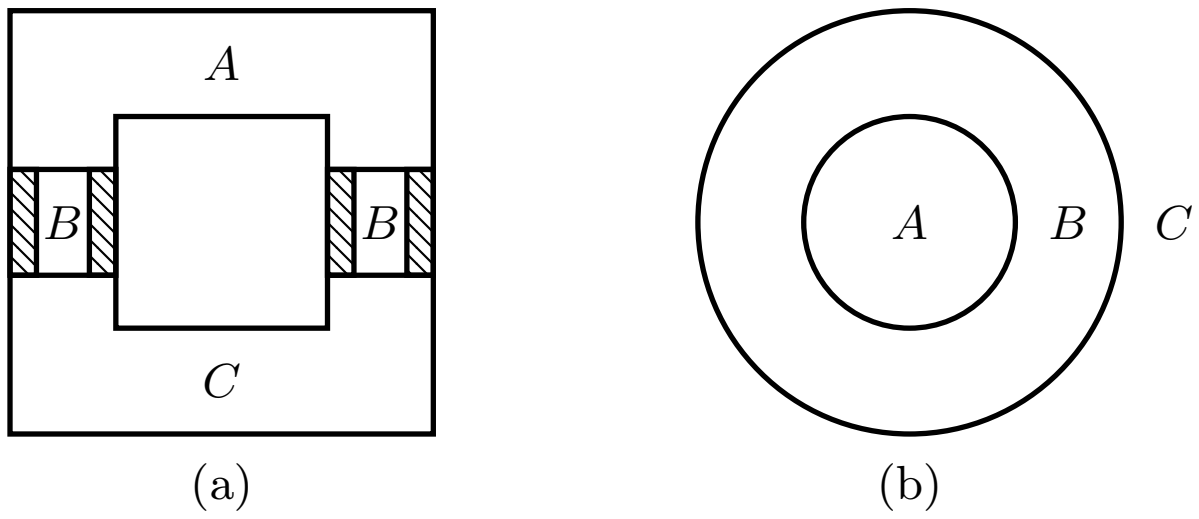
\begin{figure}[h]
    \centering
    \begin{tikzpicture}[line width=1pt, scale=0.7]
    \draw[] (-2, -2) -- ++ (4,0) -- ++ (0, 4) -- ++ (-4, 0) -- cycle;
    \draw[] (-1, -1) -- ++ (2,0) -- ++ (0, 2) -- ++ (-2, 0) -- cycle;
    \draw[] (-2, -0.5) -- ++ (1, 0);
    \draw[] (-2, 0.5) -- ++ (1, 0);
    \draw[] (1, -0.5) -- ++ (1, 0);
    \draw[] (1, 0.5) -- ++ (1, 0);

    \draw[pattern=north west lines] (-2, -0.5) -- ++ (0.25, 0) -- ++ (0, 1) -- ++ (-0.25, 0) -- cycle;
    \draw[pattern=north west lines] (-1.25, -0.5) -- ++ (0.25, 0) -- ++ (0, 1) -- ++ (-0.25, 0) -- cycle;

    \draw[pattern=north west lines] (1.75, -0.5) -- ++ (0.25, 0) -- ++ (0, 1) -- ++ (-0.25, 0) -- cycle;
    \draw[pattern=north west lines] (1, -0.5) -- ++ (0.25, 0) -- ++ (0, 1) -- ++ (-0.25, 0) -- cycle;

    \node[] () at (0, 1.5) {$A$};
    \node[] () at (0, -1.5) {$C$};
    \node[] () at (-1.5, 0) {$B$};
    \node[] () at (1.5, 0) {$B$};
    \node[] () at (0, -2.5) {(a)};

    \begin{scope}[xshift=6.5cm]
    \draw[] (0,0) circle (2cm);
    \draw[] (0,0) circle (1cm);
    \node[] () at (0,0) {$A$};
    \node[] () at (1.5,0) {$B$};
    \node[] () at (2.5,0) {$C$};
    \node[] () at (0, -2.5) {(b)};
        
    \end{scope}

    \end{tikzpicture}
    \caption{(a) The subsystems used in the construction of our mixed-state topological invariant. The dashed region is $E$. (b) The subsystems used in the definition of Markov length.}
    \label{fig:subsystems}
\end{figure}

We now introduce our quantity, which we refer to as the \emph{recoverability index} $\chi$. Consider a set of subsystems shown in Fig.~\ref{fig:subsystems}. The recoverability index is
\begin{equation}
    \chi = F(A:C|B;E)^{-1}_{\rho},
\end{equation}
where $F(A:C|B;E)_{\rho}$ is the \emph{fidelity of recovery} for a state $\rho$~\cite{Seshadreesan2015,berta2016fidelity}:
\begin{equation}
    F(A:C|B;E)_{\rho} = \max_{\Phi:BE\to BC} F(\rho_{ABC}, \mathcal{I}_A\otimes \Phi(\rho_{ABE})).
\end{equation}
Here $F(\rho, \sigma)$ is the fidelity and $\Phi$ is taken to be a quantum channel acting on density matrices over $BE$, mapping them to density matrices over $BC$. It was recently shown that this quantity is an invariant for certain pure state phases~\cite{DraftOther}. We extend the applicability of this quantity to mixed-state phases. 

Physically, the recoverability index aims to quantify the degree to which an information can be encoded nonlocally in the given system. For pure-state phases, $\chi =\mathcal{D}^2$, where $\mathcal{D}^2$ is the total quantum dimension~\cite{DraftOther}. There is no known expression more generally, though a natural conjecture would be that this quantity is the square of the total quantum dimension of a premodular anyon theory~\cite{ellison2024classificationmixedstatetopologicalorders}. We demonstrate several calculations that are consistent with this conjecture, leaving the more general case for future work.

A few remarks are in order. First, while the recoverability index may seem difficult to compute, it can be analytically computed in some examples, as we show later in this paper. Second, even numerically, the complexity of computing $\chi$ is no different from computing the entanglement entropy of a region of comparable size; this is because the fidelity of recovery can be formulated as a semi-definite programming whose runtime scales polynomially with the dimension of $ABCE$~\cite{berta2016fidelity}. As such, while we leave the numerical studies for future work, we expect such calculation to be tractable. 

\section{Fidelity of recovery} 
Because the recoverability index is defined in terms of the fidelity of recovery, it will be useful to discuss its properties first. First of all, we note that $F(A:C|B;E)_{\rho}$ is invariant under a channel of a tensor product form over $\Phi = \Phi_A\otimes \Phi_B\otimes \Phi_C \otimes \Phi_E$ which is \emph{locally reversible}. This means that there is a recovery map of a tensor product form $\mathcal{R}= \mathcal{R}_A\otimes \mathcal{R}_B \otimes \mathcal{R}_C \otimes \mathcal{R}_E$ where it satisfies the relation $\mathcal{R} \circ \Phi (\rho) = \rho$. Note this does not necessarily mean that $\mathcal{R} \circ \Phi=\mathcal{I}$, where $\mathcal{I}$ is an identity channel; the recovery map only needs to work on the given state $\rho$. Under this map, we get
\begin{equation}
    F(A:C|B;E)_{\rho} = F(A:C|B;E)_{\Phi(\rho)}.\label{eq:for_local_reversibility}
\end{equation}
Additionally, it satisfies the following set of inequalities~\cite{DraftOther}.

\noindent
\textbf{Monotonicity}: Let $A'\subseteq A$, $C' \subseteq C$, and $E' \supseteq E$.
\begin{equation}
F(A:C|B;E)_{\rho} \leq F(A':C'|B;E')_{\rho}.
\label{eq:monotonicity}
\end{equation}
\noindent
\textbf{Conditioning inequality I}: Let $ABC=A'B'C'$ and $B'\supseteq B$.
\begin{equation}
    F(A:C|B;E)_{\rho} \leq F(A':C'|B'; E)_{\rho}.
    \label{eq:sm1}
\end{equation}
\noindent
\textbf{Conditioning inequality II}: Let $BE=B'E'$ and $B'\subseteq B$.
\begin{equation}
    F(A:C|B;E)_{\rho} \leq F(A:C|B'; E')_{\rho}.
    \label{eq:sm2}
\end{equation}
The proofs of Eq.~\eqref{eq:monotonicity},~\eqref{eq:sm1}, and~\eqref{eq:sm2} follow from a comparison of the optimization domains. (The ones on the left are subsets of the ones on the right.) The proof of Eq.~\eqref{eq:for_local_reversibility} uses a similar idea; see the Supplemental Material.

\section{Local reversibility} 

A crucial property of the recoverability index is that it is invariant under constant-depth channels that are locally reversible on the input state. We first describe this assumption precisely.

Let $\mathcal{E}_X$ be a channel acting on a disk-like subsystem $X$. We say that $\mathcal{E}_X$ is \emph{locally reversible} on $\rho$ if there is a channel $\mathcal{R}_{X'}$ on an enlarged subsystem $X'\supset X$ such that~\cite{sang2025localreversibility}
\begin{equation}
    \mathcal{R}_{X'} \circ \mathcal{E}_X(\rho) \approx \rho. \label{eq:local_reversibility}
\end{equation}
We take $X'$ to be the set of sites of distance at most $\ell_b$ away from $X$ and require the approximation error $\delta(\ell_b)$, measured in the purified distance [Eq.~\eqref{eq:purified_distance}], to decay rapidly in $\ell_b$. Note that this is a property of the channel \emph{together with} the input state $\rho$; we do not require $\mathcal{R}_{X'}\circ \mathcal{E}_X$ to be the identity channel. Writing $\rho' = \mathcal{E}_X(\rho)$, we also have $\mathcal{E}_X\circ \mathcal{R}_{X'}(\rho') \approx \rho'$, so $\rho$ and $\rho'$ can be locally converted into each other.

A useful sufficient condition for local reversibility is a finite Markov length~\cite{sang2024stabilitymixedstatequantumphases}. A state has a Markov length of at most $\xi$ if the conditional mutual information $I(A:C|B)_{\rho} = S(\rho_{AB}) + S(\rho_{BC}) - S(\rho_B) - S(\rho_{ABC})$, where $S(\rho) = -\text{Tr}(\rho \log \rho)$ is the von Neumann entropy, satisfies
\begin{equation}
    I(A:C|B)_{\rho} \leq \text{poly}(\min(|A|, |C|)) e^{-\text{dist}(A,C)/\xi}
    \label{eq:markov_length}
\end{equation}
for the set of subsystems shown in Fig.~\ref{fig:subsystems}(b). If the Markov length remains finite along the path from $\rho$ to $\mathcal{E}_X(\rho)$, Eq.~\eqref{eq:local_reversibility} holds with $\delta(\ell_b)$ decaying exponentially in $\ell_b/\xi$~\cite{sang2024stabilitymixedstatequantumphases}.\footnote{However, the converse need not hold~\cite{newsom2026instability,negari2026instability,chen2026markov}.}

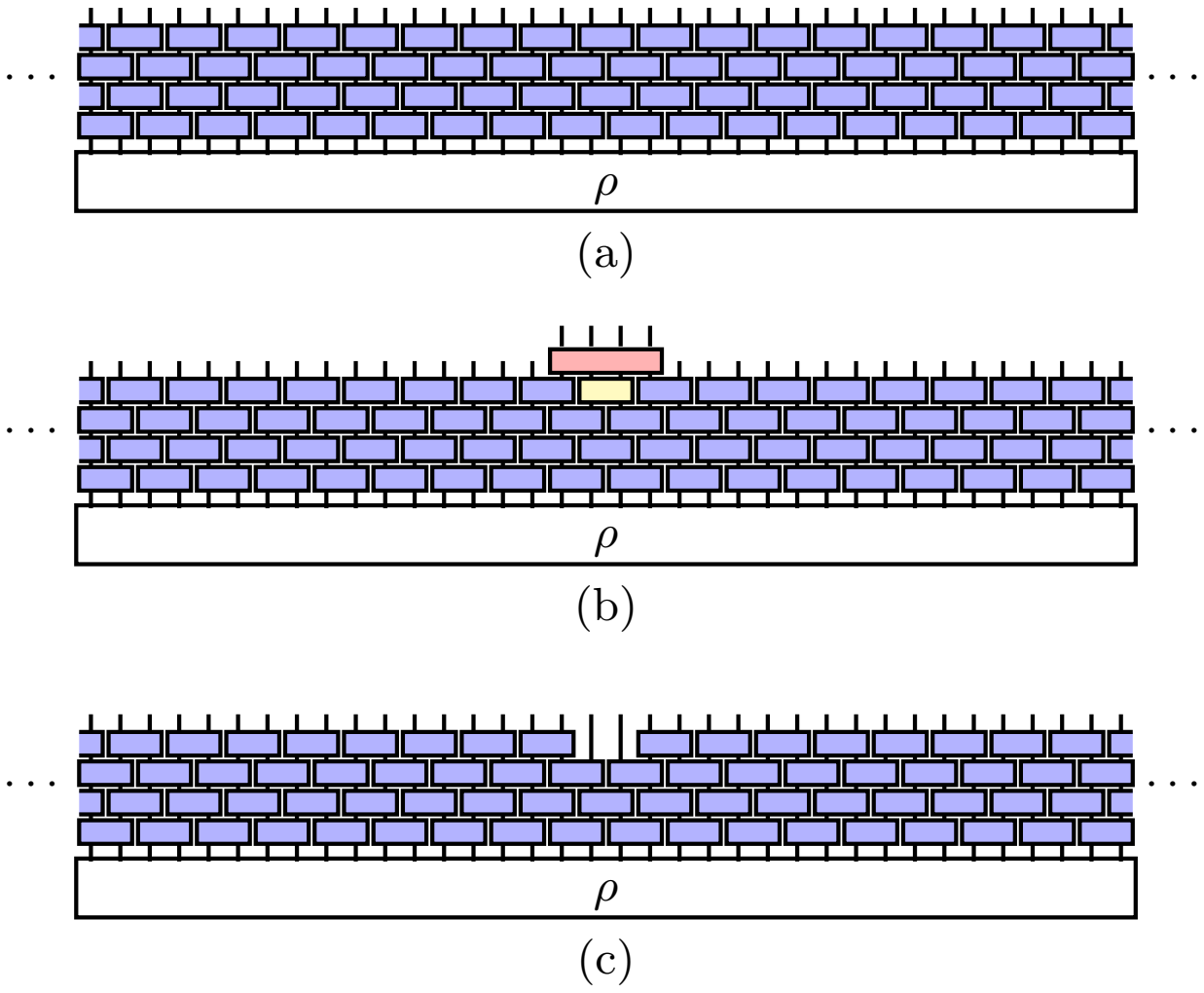
\begin{figure}[h]
    \centering
    \begin{tikzpicture}[every path/.style={thick},scale=0.4]
    \draw[] (-3.5,0.75) -- (14.5, 0.75) -- ++ (0, -1) -- ++ (-18, 0) -- cycle;
    \node[] () at (-3.5+9, 0.125) {$\rho$};
    \foreach \x in {-7,...,28}
    {
    \draw[] (\x * 0.5+0.25, 0.7) -- ++ (0,2.5);
    }
    \foreach \x in {-3,...,14}
    {
    \foreach \y in {1,...,2}
    {
    \draw[fill=blue!30!white] (\x-0.45, \y) -- ++ (0.9, 0) -- ++ (0, 0.4) -- ++ (-0.9, 0) -- ++ (0, -0.4) -- cycle;
    }
    }
    \foreach \x in {-3,...,13}
    {
    \foreach \y in {1,...,2}
    {
    \draw[fill=blue!30!white] (\x-0.45+0.5, \y+0.5) -- ++ (0.9, 0) -- ++ (0, 0.4) -- ++ (-0.9, 0) -- ++ (0, -0.4) -- cycle;
    }
    }
    \draw[fill=blue!30!white] (-3-0.45, 1+0.5) -- ++ (0.4, 0) -- ++ (0, 0.4) -- ++ (-0.4, 0);
    \draw[fill=blue!30!white] (-3-0.45, 2+0.5) -- ++ (0.4, 0) -- ++ (0, 0.4) -- ++ (-0.4, 0);
    \draw[fill=blue!30!white] (14+0.45, 1+0.5) -- ++ (-0.4, 0) -- ++ (0, 0.4) -- ++ (0.4, 0);
    \draw[fill=blue!30!white] (14+0.45, 2+0.5) -- ++ (-0.4, 0) -- ++ (0, 0.4) -- ++ (0.4, 0);
    \node[] at (-4.2, 2.0) {$\cdots$};
    \node[] at (15.2, 2.0) {$\cdots$};
    \node[] () at (-3.5+9, -1) {(a)};

    \begin{scope}[yshift=-6cm]
    
    \draw[] (-3.5,0.75) -- (14.5, 0.75) -- ++ (0, -1) -- ++ (-18, 0) -- cycle;
    \node[] () at (-3.5+9, 0.125) {$\rho$};
    \foreach \x in {-7,...,28}
    {
    \draw[] (\x * 0.5+0.25, 0.7) -- ++ (0,2.5);
    }
    \foreach \x in {-3,...,14}
    {
    \foreach \y in {1,...,2}
    {
    \draw[fill=blue!30!white] (\x-0.45, \y) -- ++ (0.9, 0) -- ++ (0, 0.4) -- ++ (-0.9, 0) -- ++ (0, -0.4) -- cycle;
    }
    }
    \foreach \x in {-3,...,13}
    {
    \foreach \y in {1,...,2}
    {
    \draw[fill=blue!30!white] (\x-0.45+0.5, \y+0.5) -- ++ (0.9, 0) -- ++ (0, 0.4) -- ++ (-0.9, 0) -- ++ (0, -0.4) -- cycle;
    }
    }

    \draw[fill=yellow!30!white] (5-0.45+0.5, 2+0.5) -- ++ (0.9, 0) -- ++ (0, 0.4) -- ++ (-0.9, 0) -- ++ (0, -0.4) -- cycle;
    \draw[fill=red!30!white] (5-0.45+0.5-0.5, 2+0.5+0.5) -- ++ (1.9, 0) -- ++ (0, 0.4) -- ++ (-1.9, 0) -- ++ (0, -0.4) -- cycle;

    \draw[] (9 * 0.5+0.25, 0.7+2.75) -- ++ (0,0.35);
    \draw[] (10 * 0.5+0.25, 0.7+2.75) -- ++ (0,0.35);
    \draw[] (11 * 0.5+0.25, 0.7+2.75) -- ++ (0,0.35);
    \draw[] (12 * 0.5+0.25, 0.7+2.75) -- ++ (0,0.35);
    
    \draw[fill=blue!30!white] (-3-0.45, 1+0.5) -- ++ (0.4, 0) -- ++ (0, 0.4) -- ++ (-0.4, 0);
    \draw[fill=blue!30!white] (-3-0.45, 2+0.5) -- ++ (0.4, 0) -- ++ (0, 0.4) -- ++ (-0.4, 0);
    \draw[fill=blue!30!white] (14+0.45, 1+0.5) -- ++ (-0.4, 0) -- ++ (0, 0.4) -- ++ (0.4, 0);
    \draw[fill=blue!30!white] (14+0.45, 2+0.5) -- ++ (-0.4, 0) -- ++ (0, 0.4) -- ++ (0.4, 0);
    \node[] at (-4.2, 2.0) {$\cdots$};
    \node[] at (15.2, 2.0) {$\cdots$};
    
    \node[] () at (-3.5+9, -1) {(b)};
        
    \end{scope}
    \begin{scope}[yshift=-12cm]
    
    \draw[] (-3.5,0.75) -- (14.5, 0.75) -- ++ (0, -1) -- ++ (-18, 0) -- cycle;
    \node[] () at (-3.5+9, 0.125) {$\rho$};
    \foreach \x in {-7,...,28}
    {
    \draw[] (\x * 0.5+0.25, 0.7) -- ++ (0,2.5);
    }
    \foreach \x in {-3,...,14}
    {
    \foreach \y in {1,...,2}
    {
    \draw[fill=blue!30!white] (\x-0.45, \y) -- ++ (0.9, 0) -- ++ (0, 0.4) -- ++ (-0.9, 0) -- ++ (0, -0.4) -- cycle;
    }
    }
    \foreach \x in {-3,...,4}
    {
    \foreach \y in {1,...,2}
    {
    \draw[fill=blue!30!white] (\x-0.45+0.5, \y+0.5) -- ++ (0.9, 0) -- ++ (0, 0.4) -- ++ (-0.9, 0) -- ++ (0, -0.4) -- cycle;
    }
    }
    \foreach \x in {5}
    {
    \foreach \y in {1}
    {
    \draw[fill=blue!30!white] (\x-0.45+0.5, \y+0.5) -- ++ (0.9, 0) -- ++ (0, 0.4) -- ++ (-0.9, 0) -- ++ (0, -0.4) -- cycle;
    }
    }

    \foreach \x in {6,...,13}
    {
    \foreach \y in {1,...,2}
    {
    \draw[fill=blue!30!white] (\x-0.45+0.5, \y+0.5) -- ++ (0.9, 0) -- ++ (0, 0.4) -- ++ (-0.9, 0) -- ++ (0, -0.4) -- cycle;
    }
    }

    \draw[fill=blue!30!white] (-3-0.45, 1+0.5) -- ++ (0.4, 0) -- ++ (0, 0.4) -- ++ (-0.4, 0);
    \draw[fill=blue!30!white] (-3-0.45, 2+0.5) -- ++ (0.4, 0) -- ++ (0, 0.4) -- ++ (-0.4, 0);
    \draw[fill=blue!30!white] (14+0.45, 1+0.5) -- ++ (-0.4, 0) -- ++ (0, 0.4) -- ++ (0.4, 0);
    \draw[fill=blue!30!white] (14+0.45, 2+0.5) -- ++ (-0.4, 0) -- ++ (0, 0.4) -- ++ (0.4, 0);
    \node[] at (-4.2, 2.0) {$\cdots$};
    \node[] at (15.2, 2.0) {$\cdots$};
    
    \node[] () at (-3.5+9, -1) {(c)};
        
    \end{scope}
    \end{tikzpicture}
    \caption{(a) A constant-depth quantum channel applied to $\rho$ (b) Under local reversibility, each local channel (yellow) can be reversed approximately by another channel (red). (c) After the local recovery, the yellow channel is removed.}
    \label{fig:circuit_family}
\end{figure}

From now on, we consider a constant-depth quantum channel circuit that is locally reversible on its input. More precisely, write the circuit as $\mathcal{C}_T\cdots\mathcal{C}_1$, with each layer $\mathcal{C}_t = \prod_x \mathcal{E}_{t,x}$ a product of non-overlapping local channels. We require that every gate $\mathcal{E}_{t,x}$ is locally reversible [Eq.~\eqref{eq:local_reversibility}] on every state in the family
\begin{equation}
    \{\mathcal{C}'_t\mathcal{C}_{t-1}\cdots\mathcal{C}_{1}[\rho]:\ \ \forall t,\ \forall \mathcal{C}'_t\subseteq\mathcal{C}_t\}
\end{equation}
on which it can act, where $\mathcal{C}'_t$ runs over all single-layer circuits composed of a subset of gates in $\mathcal{C}_t$ [Fig.~\ref{fig:circuit_family}]~\cite{sang2025localreversibility}. 

\section{Stability}
Using local reversibility, we prove bounds on the recoverability index under constant-depth quantum channels. This bound essentially states that, if the recoverability index is invariant under topology-preserving deformations of the subsystems prior to applying the channel, it is invariant under the channel. The invariance under topology-preserving deformation is a nontrivial assumption that needs to be verified. We discuss one such example later. 

The proof of the stability follows the argument of Ref.~\cite{DraftOther}, which we sketch below briefly. At a high level, the key idea is to prove that, for a constant-depth channel $\Phi$, $F(A:C|B;E)_{\Phi(\rho)}$ is upper bounded by $F(A':C'|B';E')_{\rho}$ for some deformed subsystems $A'B'C'E'$, which are nonetheless topologically equivalent to $ABCE$. We will provide an argument assuming that each local channel is perfectly reversible. In practice, this is not the case [Eq.~\eqref{eq:local_reversibility}]. However, the error can be estimated simply by counting how many times the recovery map was applied, as we explain later.

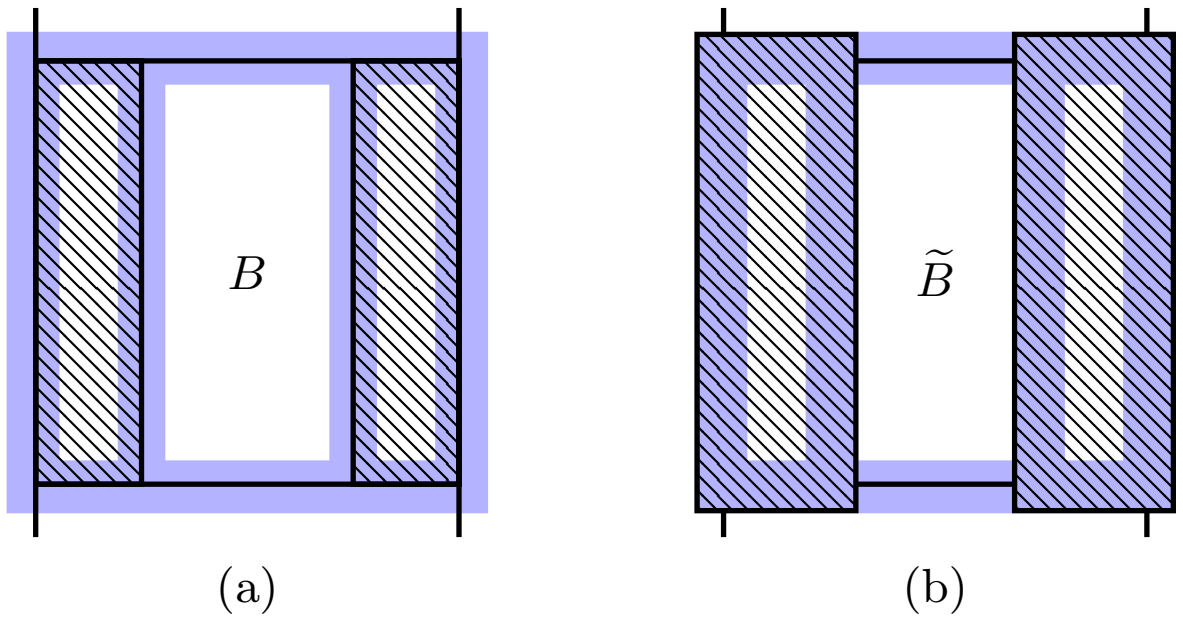
\begin{figure}[h]
    \centering
    \begin{tikzpicture}[line width=1pt, scale=0.7]
    

    \filldraw[blue!30!white] (-2.25, -2.25) -- (2.25, -2.25) -- (2.25, 2.25) -- (-2.25, 2.25) -- cycle;
    
    \filldraw[white] (-1.75, -1.75) -- (-1.25, -1.75) -- (-1.25, 1.75) -- (-1.75, 1.75) -- cycle;

    \filldraw[white] (1.75, -1.75) -- (1.25, -1.75) -- (1.25, 1.75) -- (1.75, 1.75) -- cycle;

    \filldraw[white] (-0.75, -1.75) -- (0.75, -1.75) -- (0.75, 1.75) -- (-0.75, 1.75) -- cycle;

    \draw[] (-2, -2) -- ++ (4, 0) -- ++ (0, 4) -- ++ (-4, 0) -- cycle;
    \draw[] (-2, -2.5) -- ++ (0, 5);
    \draw[] (2, -2.5) -- ++ (0, 5);

    \draw[pattern=north west lines] (-2, -2) -- ++ (1, 0) -- ++ (0, 4) -- ++ (-1, 0) -- cycle;
    \draw[pattern=north west lines] (1, -2) -- ++ (1, 0) -- ++ (0, 4) -- ++ (-1, 0) -- cycle;

    \node[] () at (0, 0) {$B$};
    \node[] () at (0, -3) {(a)};

    \begin{scope}[xshift=6.5cm]
        \filldraw[blue!30!white] (-2.25, -2.25) -- (2.25, -2.25) -- (2.25, 2.25) -- (-2.25, 2.25) -- cycle;
    
    \filldraw[white] (-1.75, -1.75) -- (-1.25, -1.75) -- (-1.25, 1.75) -- (-1.75, 1.75) -- cycle;

    \filldraw[white] (1.75, -1.75) -- (1.25, -1.75) -- (1.25, 1.75) -- (1.75, 1.75) -- cycle;

    \filldraw[white] (-0.75, -1.75) -- (0.75, -1.75) -- (0.75, 1.75) -- (-0.75, 1.75) -- cycle;

    \draw[] (-0.75, -2) -- ++ (1.5,0);
    \draw[] (-0.75, 2) -- ++ (1.5,0);
    \draw[] (-2, -2.5) -- ++ (0, 0.25);
    \draw[] (-2, 2.5) -- ++ (0, -0.25);
    \draw[] (2, -2.5) -- ++ (0, 0.25);
    \draw[] (2, 2.5) -- ++ (0, -0.25);

    \draw[pattern=north west lines] (-2.25, -2.25) -- ++ (1.5, 0) -- ++ (0, 4.5) -- ++ (-1.5, 0) -- cycle;
    \draw[pattern=north west lines] (0.75, -2.25) -- ++ (1.5, 0) -- ++ (0, 4.5) -- ++ (-1.5, 0) -- cycle;

    \node[] () at (0, 0) {$\widetilde{B}$};
    \node[] () at (0, -3) {(b)};
    \end{scope}
    \end{tikzpicture}
    \caption{(a) Local view of the left part of $B$ and $E$ (dashed region) in Fig.~\ref{fig:subsystems}(a). The blue region is the support of the local channels. (b) The deformed regions $\widetilde{B}\subset B$ and $\widetilde{E}\supset E$ (dashed). }
    \label{fig:removing_gates}
\end{figure}

One simplification we can make is that the local channels supported strictly on each of the subsystems ($A, B, C, E,$ and the complement of these regions) can be removed. For the traced-out region, i.e., the complement, the channel can be removed by using the trace-preserving condition. For the other regions, this follows from local reversibility, together with Eq.~\eqref{eq:for_local_reversibility}. 
Moreover, using the monotonicity [Eq.~\eqref{eq:monotonicity}], the resulting fidelity of recovery is upper bounded by the one in which $A$ and $C$ is reduced. Therefore, for the purpose of obtaining an upper bound, it suffices to consider the setup in which the local channels are applied on boundaries surrounding $B$ and $E$ [Fig.~\ref{fig:removing_gates}(a)].

Next, using the monotonicity [Eq.~\eqref{eq:monotonicity}] and the conditioning inequality [Eq.~\eqref{eq:sm2}], we can expand $E$ whilst shrinking $B$, obtaining a yet another upper bound [Fig.~\ref{fig:removing_gates}(b)]. The channels supported strictly in the deformed regions can be removed again using Eq.~\eqref{eq:for_local_reversibility}. 

Similarly, now we can expand $\widetilde{B}$ in Fig.~\ref{fig:removing_gates} whilst reducing $A$ and $C$, keeping $E'$ intact. (Let us call this as $\widetilde{B}'.$) This way, all the channels are supported strictly inside $\widetilde{B}'\widetilde{E}$. After removing the gates using Eq.~\eqref{eq:for_local_reversibility}, we are only left with channels supported nontrivially on both $\widetilde{B}'$ and $\widetilde{E}$. These channels can be removed by expanding $\widetilde{E}$ whilst reducing $\widetilde{B}'$, keeping $\widetilde{B}'\widetilde{E}$ intact [Eq.~\eqref{eq:sm2}]. Throughout this process all the deformations of the subsystems preserve their topologies, and as such,
\begin{equation}
    F(A:C|B;E)_{\Phi(\rho)} \leq F(A':C'|B';E')_{\rho}
\end{equation}
for some subsystems $A'B'C'E'$ that are topologically equivalent to $ABCE$. 

Because the same argument can be applied in the other direction, we in fact get
\begin{equation}
\begin{aligned}
  F(A'':C''|B'';E'')_{\rho}  &\leq F(A:C|B;E)_{\Phi(\rho)} 
\end{aligned}
\label{eq:stability}
\end{equation}
for a topologically equivalent subsystem $A'B'C'E'$ and $A''B''C''E''$.  If the recovery works imperfectly [Eq.~\eqref{eq:local_reversibility}], one can instead use the continuity of the fidelity of recovery to estimate this error. To that end, we use the purified distance
\begin{equation}
    P(\rho, \sigma):= \sqrt{1-F(\rho, \sigma)},\label{eq:purified_distance}
\end{equation}
which is a metric on the space of density matrices that is non-increasing under quantum channels~\cite{tomamichel2010duality}. Define $P(A:C|B;E)_{\rho} = \sqrt{1-F(A:C|B;E)_{\rho}}$. Using the triangle inequality and the data processing inequality, we obtain 
\begin{equation}
\begin{aligned}
  P(A'':C''|B'';E'')_{\rho}-2m\delta  &\leq P(A:C|B;E)_{\Phi(\rho)} \\ &\leq P(A':C'|B';E')_{\rho} + 2m\delta,
\end{aligned}
\label{eq:stability_robust}
\end{equation}
where $m$ is the number of times a recovery map has been applied and $\delta$ is the error associated with each recovery map. (Any other distance measure that is continuous and satisfies the data processing inequality, such as the trace distance, would serve the same purpose.)

Without loss of generality, let us assume that the length scale of the subsystems is $\ell$, so that $m=O(\text{poly}(\ell))$. If the error in Eq.~\eqref{eq:local_reversibility} decays exponentially, $\delta \sim e^{-\ell_b/\xi}$ for some length scale $\xi$, it suffices to choose $\ell_b \sim \xi \log (\ell/\epsilon)$ to ensure $2m\delta \leq \epsilon$. Therefore, choosing $\ell$ and $\ell_b$ to be sufficiently large, the error becomes vanishingly small. 

A few remarks are in order. First of all, the recoverability index provides a \emph{lower bound} for the well-known topological entanglement entropy~\cite{kitaev2006topological,levin2006detecting}:
\begin{equation}
    -\log F(A:C|B;E)_{\rho} \leq I(A:C|BE)_{\rho},\label{eq:lower_bound}
\end{equation}
where $I(A:C|BE)_{\rho} = S(\rho_{ABE}) + S(\rho_{BCE}) - S(\rho_{BE}) - S(\rho_{ABCE})$ is the conditional mutual information~\cite{fawzi2015quantum}. Secondly, the invariance of the recoverability index under topology-preserving deformations follows straightforwardly from the existence of a local map that extends a local reduced density matrix to a density matrix over a larger subsystem~\cite{shi2020fusion,DraftOther}.

\section{Recoverability index: exact calculation}

In order to prove that the recoverability index is a topological invariant using Eq.~\eqref{eq:stability} and~\eqref{eq:stability_robust}, one must show it is invariant under topology-preserving deformation of the subsystems. 
One class of examples is pure-state phases, for which the recoverability becomes the total quantum dimension of the underlying anyon theory under the entanglement bootstrap axioms~\cite{shi2020fusion,DraftOther}.
Here we compute this quantity for a nontrivial mixed state phase. Specifically, we consider a state obtained by applying a maximal dephasing map to the toric code, denoted as $\rho$. We shall use the usual convention of qubits being placed on edges. The vertex and the plaquette stabilizers are denoted as $A_s$ and $B_p$, respectively.

For this particular example, it would suffice to compute the recoverability index for the case in which $E$ is an empty set. This is because the recoverability index with respect to the partition in Fig.~\ref{fig:subsystems}(a) can be shown to be lower and upper bounded by a version in which $E$ is set to an empty set. Both quantities turn out to be the same, pinning down the exact value of the recoverability index.

Let us begin with a lower bound. Note that $F(A:C|B;E)_{\rho} \geq F(A:C|BE;\varnothing)_{\rho}$. Choosing the recovery map $\Phi:BE \to BCE$ to be the Petz map $\Phi(\cdot) = \rho_{BCE}^{\frac{1}{2}} \rho_{BE}^{-\frac{1}{2}}(\cdot)\rho_{BE}^{-\frac{1}{2}}\rho_{BCE}^{\frac{1}{2}} $~\cite{Petz1988},  we can obtain a lower bound. The resulting state (denoted as $\rho_{ABCE}'$) is related to the dephased toric code state as
\begin{equation}
    \rho_{ABCE}' = \frac{\rho_{ABCE} + U\rho_{ABCE} U^{\dagger}}{2},
    \label{eq:max_ent}
\end{equation}
where $U$ is the red string operator shown in Fig.~\ref{fig:string_upper_bound}; see Supplemental Material. Since $\rho_{ABCE}$ and $U\rho_{ABCE} U^{\dagger}$ are orthogonal $F(\rho_{ABCE}, \rho_{ABCE}') = \frac{1}{2}$.

\begin{figure}[h]
    \centering
    \begin{tikzpicture}[line width=1pt, scale=0.7]
    \draw[] (-2, -2) -- ++ (4,0) -- ++ (0, 4) -- ++ (-4, 0) -- cycle;
    \draw[] (-1, -1) -- ++ (2,0) -- ++ (0, 2) -- ++ (-2, 0) -- cycle;
    \draw[] (-2, -0.5) -- ++ (1, 0);
    \draw[] (-2, 0.5) -- ++ (1, 0);
    \draw[] (1, -0.5) -- ++ (1, 0);
    \draw[] (1, 0.5) -- ++ (1, 0);

    \begin{scope}
    
    \foreach \y in {-2, -1, 0, 1, 2}
    {
        \draw[red, line width=1.5pt] (-0.125, 1.5+\y*0.25) -- ++ (0.25,0);
    }

    \draw[dotted, line width=1pt] (-0.625, 0.875) -- ++ (1.25, 0) -- ++ (0, 1.25) -- ++ (-1.25, 0) -- cycle;
    \end{scope}

    \draw[pattern=north west lines] (-2, -0.5) -- ++ (0.25, 0) -- ++ (0, 1) -- ++ (-0.25, 0) -- cycle;
    \draw[pattern=north west lines] (-1.25, -0.5) -- ++ (0.25, 0) -- ++ (0, 1) -- ++ (-0.25, 0) -- cycle;

    \draw[pattern=north west lines] (1.75, -0.5) -- ++ (0.25, 0) -- ++ (0, 1) -- ++ (-0.25, 0) -- cycle;
    \draw[pattern=north west lines] (1, -0.5) -- ++ (0.25, 0) -- ++ (0, 1) -- ++ (-0.25, 0) -- cycle;

    \node[] () at (1.5, 1.5) {$A$};
    \node[] () at (0, -1.5) {$C$};
    \node[] () at (-1.5, 0) {$B$};
    \node[] () at (1.5, 0) {$B$};
    \node[] () at (0, -2.5) {(a)};

    \begin{scope}[xshift=5.5cm]
    \foreach \x in {-3, -2, -1, 0, 1, 2}
    {
    \draw[line width=0.5pt] (\x*0.8+0.4, -2) -- ++ (0, 4);
    }
    \foreach \y in {-2, -1, 0, 1, 2}
    {
    \draw[line width=0.5pt] (-2, \y) -- ++ (4,0);
    }
    \foreach \y in {-2, -1, 0, 1, 2}
    {
    \draw[red, line width=1.5pt] (-0.4, \y) -- ++ (0.8,0);
    \node[above] () at (0, \y) {\footnotesize \color{red} $X$};
    }

    \node[] () at (0, -2.5) {(b)};
        
    \end{scope}
    \end{tikzpicture}
    \caption{(a) A $X$-type string operator (red) supported on $A$. The reduced density matrix of the dephased toric code is invariant under this operator. (b) The lattice structure of the dotted region in (a).}
    \label{fig:string_upper_bound}
\end{figure}
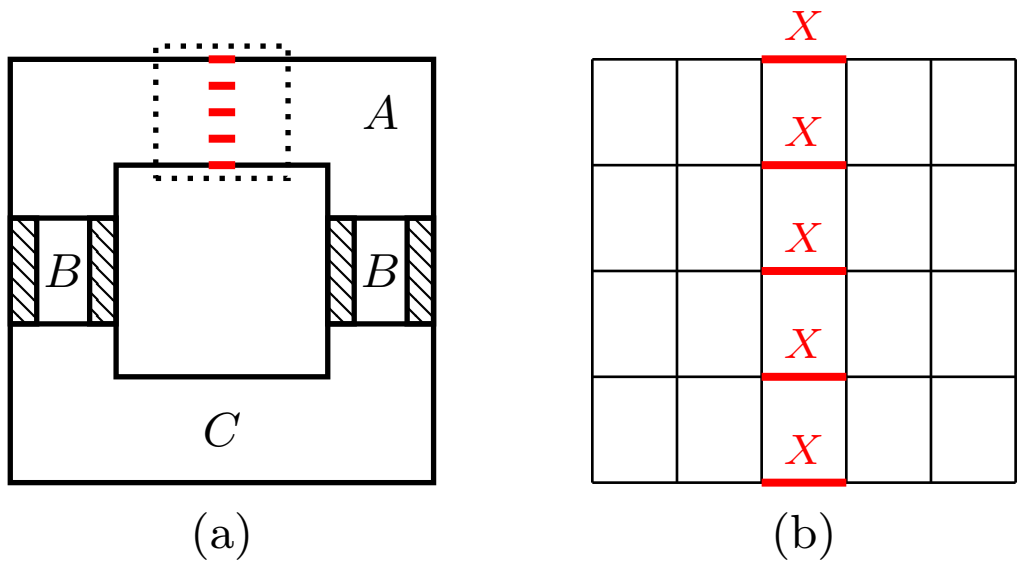

Now we derive a matching upper bound. Recall that our aim is to compute the fidelity of recovery, which involves the fidelity between the original state $\rho_{ABC}$ and the recovered state $\widetilde{\rho}_{ABC} :=\mathcal{I}_A \otimes \Phi_{BE\to BC}(\rho_{ABE})$. Our approach is to consider a sequence of channels whose action on these states is
\begin{equation}
\begin{aligned}
    \rho_{ABC} &\to \rho_{X} \otimes |0{\rangle}{\langle} 0|\\
    \widetilde{\rho}_{ABC} &\to q\rho_{X}' \otimes |0{\rangle}{\langle} 0| + (1-q) \omega_{X} \otimes |1{\rangle}{\langle} 1|,
\end{aligned} \label{eq:channel_want}
\end{equation}
for an annulus $X\subset ABC$, where $q \in [0, 1]$ and $\omega_{ABC}$ depend on $\Phi_{BE\to BC}$. Here $|0\rangle$ and $|1\rangle$ are two orthogonal states, encoded in an auxiliary degree of freedom. Insofar as Eq.~\eqref{eq:channel_want} is true, we are done. Because fidelity is non-increasing under channels, we obtain
\begin{equation}
    F(A:C|B;E)_{\rho} \leq q\frac{1}{2}\label{eq:upper_bound}
\end{equation}
for any channels. Then the lower bound demands $q=1$, completing the proof of the matching upper bound.

\begin{figure}[t]
    \centering
    \begin{tikzpicture}[line width=1pt, scale=0.7]
    \draw[] (-2, -2) -- ++ (4,0) -- ++ (0, 4) -- ++ (-4, 0) -- cycle;
    \draw[] (-1, -1) -- ++ (2,0) -- ++ (0, 2) -- ++ (-2, 0) -- cycle;
    \draw[] (-2, -0.5) -- ++ (1, 0);
    \draw[] (-2, 0.5) -- ++ (1, 0);
    \draw[] (1, -0.5) -- ++ (1, 0);
    \draw[] (1, 0.5) -- ++ (1, 0);

    \begin{scope}
    
    \foreach \y in {-2, -1, 0, 1, 2}
    {
        \draw[red, line width=1.5pt] (-0.125, 1.5+\y*0.25) -- ++ (0.25,0);
    }
    \end{scope}

    \draw[pattern=north west lines] (-2, -0.5) -- ++ (0.25, 0) -- ++ (0, 1) -- ++ (-0.25, 0) -- cycle;
    \draw[pattern=north west lines] (-1.25, -0.5) -- ++ (0.25, 0) -- ++ (0, 1) -- ++ (-0.25, 0) -- cycle;

    \draw[pattern=north west lines] (1.75, -0.5) -- ++ (0.25, 0) -- ++ (0, 1) -- ++ (-0.25, 0) -- cycle;
    \draw[pattern=north west lines] (1, -0.5) -- ++ (0.25, 0) -- ++ (0, 1) -- ++ (-0.25, 0) -- cycle;

    \filldraw[blue, opacity=0.3] (-1.75, 0.75) -- ++ (0.5, 0) -- ++ (0, -2) -- ++ (2.5, 0) -- ++ (0, 2) -- ++ (0.5, 0) -- ++ (0, -2.5) -- ++ (-3.5, 0) -- cycle;

    \node[] () at (1.5, 1.5) {$A$};
    \node[] () at (0, -1.5) {$C$};
    \node[] () at (-1.5, 0) {$B$};
    \node[] () at (1.5, 0) {$B$};
    \node[] () at (0, -2.5) {(a)};

    \begin{scope}[xshift=6.5cm]

    \draw[] (-2, -2) -- ++ (4,0) -- ++ (0, 4) -- ++ (-4, 0) -- cycle;
    \draw[] (-1, -1) -- ++ (2,0) -- ++ (0, 2) -- ++ (-2, 0) -- cycle;
    \draw[] (-2, -0.5) -- ++ (1, 0);
    \draw[] (-2, 0.5) -- ++ (1, 0);
    \draw[] (1, -0.5) -- ++ (1, 0);
    \draw[] (1, 0.5) -- ++ (1, 0);

    \begin{scope}
    
    \foreach \y in {-2, -1, 0, 1, 2}
    {
        \draw[red, line width=1.5pt] (-0.125, 1.5+\y*0.25) -- ++ (0.25,0);
    }
    \end{scope}

    \draw[pattern=north west lines] (-2, -0.5) -- ++ (0.25, 0) -- ++ (0, 1) -- ++ (-0.25, 0) -- cycle;
    \draw[pattern=north west lines] (-1.25, -0.5) -- ++ (0.25, 0) -- ++ (0, 1) -- ++ (-0.25, 0) -- cycle;

    \draw[pattern=north west lines] (1.75, -0.5) -- ++ (0.25, 0) -- ++ (0, 1) -- ++ (-0.25, 0) -- cycle;
    \draw[pattern=north west lines] (1, -0.5) -- ++ (0.25, 0) -- ++ (0, 1) -- ++ (-0.25, 0) -- cycle;
    \filldraw[red, opacity=0.3] (-2, 0.75) -- ++ (0.35, 0) -- ++ (0, -2.4) -- ++ (3.3, 0)-- ++ (0, 2.4) -- ++ (0.35, 0) -- ++ (0, -0.25) -- ++ (-0.25, 0) -- ++ (0, -1) -- ++ (0.25, 0) -- ++ (0, -1.5) -- ++ (-4, 0) -- ++ (0, 1.5) -- ++ (0.25, 0) -- ++ (0, 1) -- ++ (-0.25, 0) -- cycle;

    \filldraw[red, opacity=0.3] (-1, 0.75) -- ++ (-0.35, 0) -- ++ (0, -2.1) -- ++ (2.7, 0) -- ++ (0, 2.1) -- ++ (-0.35, 0) -- ++ (0, -0.25) -- ++ (0.25, 0) -- ++ (0, -1) -- ++ (-0.25, 0) -- ++ (0, -0.5) -- ++ (-2, 0) -- ++ (0, 0.5) -- ++ (-0.25, 0) -- ++ (0, 1) -- ++ (0.25, 0) -- cycle;


    \node[] () at (1.5, 1.5) {$A$};
    \node[] () at (0, -1.5) {$C$};
    \node[] () at (-1.5, 0) {$B$};
    \node[] () at (1.5, 0) {$B$};
    \node[] () at (0, -2.5) {(b)};
        
    \end{scope}
    \end{tikzpicture}
    \caption{(a) On the blue region, the measurement of the stabilizers and the dephasing map is applied. (b) On the red region, partial trace is applied.}
    \label{fig:channel_final}
\end{figure}
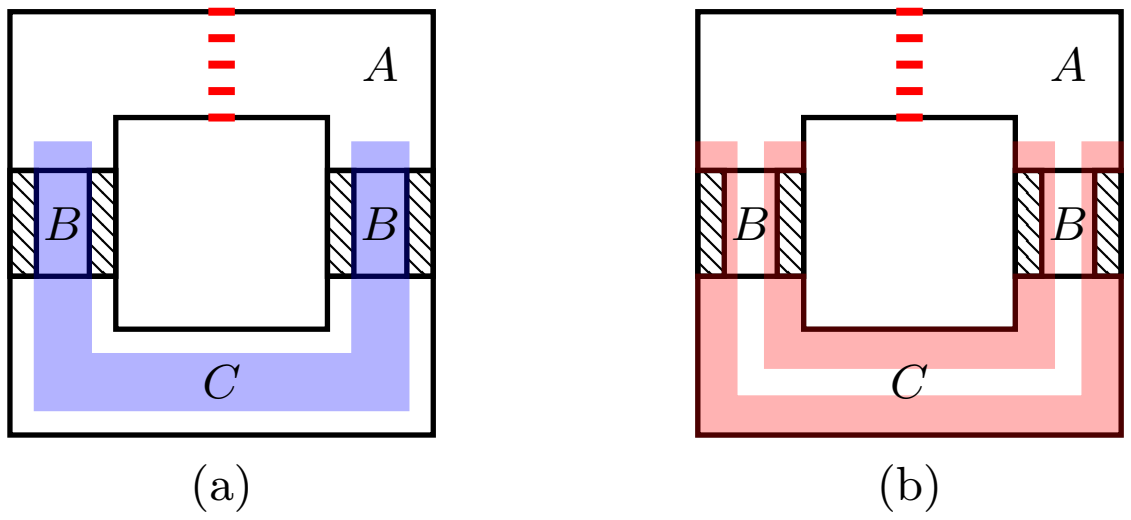

The channel that achieves Eq.~\eqref{eq:channel_want} can be constructed in the following way. First, consider the physical process in which one measures all the stabilizers in the region in Fig.~\ref{fig:channel_final}(a), and returns $|0\rangle$ if they are all satisfied and $|1\rangle$ otherwise. Second, apply the maximal dephasing map on the same region. Also apply the following map:
\begin{equation}
    (\cdot) \to \frac{1}{2}(A_s(\cdot) A_s + (\cdot))
\end{equation}
for every $A_s$ on the same region. Lastly, take a partial trace on the region in Fig.~\ref{fig:channel_final}(b). (This region is chosen such that every $B_p$ in the remaining region shares a support with at least one of the chosen $A_s$.) Because $\rho_{ABC}$ is already dephased and satisfies only the stabilizers which are products of $B_p$, the composition of these channels maps $\rho_{ABC}$ to $\rho_{X} \otimes |0{\rangle}{\langle} 0|$. 

As for $\widetilde{\rho}_{ABC}$, in the event that the measurement outcome is $|0\rangle$, we have a state on $X$ which satisfies the local $B_p$ stabilizer constraints and only those constraints. This state satisfies the following equation
\begin{equation}
    U\rho_X' U^{\dagger} = \rho_X'.
\end{equation}
because $U\rho_{ABE} U^{\dagger} =\rho_{ABE}$ and the channels we described act trivially on the support of $U$ [Fig.~\ref{fig:channel_final}(a)]. The only state that satisfies precisely these constraints is $\rho_{X}'$ [Eq.~\eqref{eq:max_ent}]; see the Supplemental Material. With this, Eq.~\eqref{eq:upper_bound} follows.

This concludes that the recoverability index for the  (maximally) dephased toric code is $2$. On the other hand, for the maximally mixed state, the recoverability index is trivially $1$; there is a simple recovery map that recovers the original state. Thus the two states cannot be connected by a constant-depth channel that is locally reversible. It is also interesting to compare these results to the thermal state of the 2D toric code at inverse temperature $\beta$, whose recoverability index is (see the Supplemental Material for the derivation)
\begin{equation}
    \chi_\beta=\frac{4}{\left[1+\sqrt{1-(\tanh\beta)^{2K}}\right]^2},
    \label{eq:thermal_index}
\end{equation}
where $K$ is the area (number of vertices or plaquettes) of the hole enclosed by $ABC$. As $\beta\to\infty$, $\chi_\beta \to 4$, the value for the toric code ground state. For any finite $\beta$ and $\sqrt{K}\gg e^{\beta}$, the index approaches $1$, agreeing with the known fact that the 2D toric code is not topologically ordered at finite temperature.

The recoverability index can also be computed exactly for several other classes of states; the derivations are given in the Supplemental Material. For stabilizer states, we obtain a closed-form expression in terms of the stabilizer tableau; for $E=\varnothing$ it reduces to $F(A:C|B;\varnothing)_{\rho}=e^{-I(A:C|B)_{\rho}}$. For the decohered boundary states of the Walker-Wang models realizing the Abelian theories in Kitaev's sixteenfold way~\cite{kitaev2006anyons,sun2026non,zhang2026decohering}, we find $\chi=4$. For the $G$ quantum double subject to maximal charge decoherence, we find $\chi=|G|$; for $G=S_3$, $\chi=6$. In the toric code, sixteenfold-way, and quantum double examples, $\chi$ equals the squared total quantum dimension of the surviving premodular anyon theory~\cite{ellison2024classificationmixedstatetopologicalorders}.

\section{Discussion}
We introduced the recoverability index, which is invariant under constant-depth quantum channels that are locally reversible on the input state. This index assumes a different value for the trivial product state and the dephased toric code state, showing that the two are in different phases. Local reversibility is also necessary for the invariance of this quantity, since otherwise the two states can be mapped into each other by a constant-depth quantum channel~\cite{sang2024stabilitymixedstatequantumphases}. This provides a reason to impose local reversibility in the definition of mixed-state phases~\cite{sang2025localreversibility}.

For future work, it is desirable to compute the exact value of the recoverability index for general mixed state phases; we conjecture that this is the square of the total quantum dimension of the premodular anyon theory~\cite{ellison2024classificationmixedstatetopologicalorders}. More precisely, it was shown in Ref.~\cite{ellison2024classificationmixedstatetopologicalorders} that mixed-state topological phases can be obtained by decohering with a subset of anyons (say $\mathcal{A}$). What remains is a set of anyons $\mathcal{C}$ that braids trivially with the ones in $\mathcal{A}$. We conjecture that the recoverability index is the squared total quantum dimension of $\mathcal{C}$, as is the case for all the examples studied in this paper.

Another interesting direction is to obtain these quantities from experiments for probing topological phases of matter in experiments. Unlike the topological entanglement entropy~\cite{kitaev2006topological,levin2006detecting}, the recoverability index is robust against constant-depth circuits and decoherence, making it a robust signature of topological order.

Lastly, it would also be interesting to understand the relation to other approaches for constructing invariants of mixed-state phases. For instance, Ogata associated a braided $C^*$-tensor category to mixed states satisfying an approximate form of Haag duality, and showed that it behaves monotonically under finite-depth quantum channels~\cite{ogata2025mixed,ogata2026note}. Whether the recoverability index is related to the total quantum dimension of this category is an interesting open question.

\begin{acknowledgments}
\textit{Acknowledgments.}---IK acknowledges support from NSF under award number PHY-2337931 and Sloan Research Fellowship. SS was supported by the SITP postdoctoral fellowship at Stanford University. Research at Perimeter Institute is supported in part by the Government of Canada through the Department of Innovation, Science and Industry Canada and by the Province of Ontario through the Ministry of Colleges and Universities. ZS is supported by the National Science Foundation
under Grant No. DRL I-TEST 2148467.
\end{acknowledgments}

\bibliography{bib}

\begin{thebibliography}{43}%
\makeatletter
\providecommand \@ifxundefined [1]{%
 \@ifx{#1\undefined}
}%
\providecommand \@ifnum [1]{%
 \ifnum #1\expandafter \@firstoftwo
 \else \expandafter \@secondoftwo
 \fi
}%
\providecommand \@ifx [1]{%
 \ifx #1\expandafter \@firstoftwo
 \else \expandafter \@secondoftwo
 \fi
}%
\providecommand \natexlab [1]{#1}%
\providecommand \enquote  [1]{``#1''}%
\providecommand \bibnamefont  [1]{#1}%
\providecommand \bibfnamefont [1]{#1}%
\providecommand \citenamefont [1]{#1}%
\providecommand \href@noop [0]{\@secondoftwo}%
\providecommand \href [0]{\begingroup \@sanitize@url \@href}%
\providecommand \@href[1]{\@@startlink{#1}\@@href}%
\providecommand \@@href[1]{\endgroup#1\@@endlink}%
\providecommand \@sanitize@url [0]{\catcode `\\12\catcode `\$12\catcode
  `\&12\catcode `\#12\catcode `\^12\catcode `\_12\catcode `\%12\relax}%
\providecommand \@@startlink[1]{}%
\providecommand \@@endlink[0]{}%
\providecommand \url  [0]{\begingroup\@sanitize@url \@url }%
\providecommand \@url [1]{\endgroup\@href {#1}{\urlprefix }}%
\providecommand \urlprefix  [0]{URL }%
\providecommand \Eprint [0]{\href }%
\providecommand \doibase [0]{https://doi.org/}%
\providecommand \selectlanguage [0]{\@gobble}%
\providecommand \bibinfo  [0]{\@secondoftwo}%
\providecommand \bibfield  [0]{\@secondoftwo}%
\providecommand \translation [1]{[#1]}%
\providecommand \BibitemOpen [0]{}%
\providecommand \bibitemStop [0]{}%
\providecommand \bibitemNoStop [0]{.\EOS\space}%
\providecommand \EOS [0]{\spacefactor3000\relax}%
\providecommand \BibitemShut  [1]{\csname bibitem#1\endcsname}%
\let\auto@bib@innerbib\@empty
\bibitem [{\citenamefont {Hastings}(2011)}]{Hastings2011}%
  \BibitemOpen
  \bibfield  {author} {\bibinfo {author} {\bibfnamefont {M.~B.}\ \bibnamefont
  {Hastings}},\ }\bibfield  {title} {\bibinfo {title} {Topological order at
  nonzero temperature},\ }\href
  {https://doi.org/10.1103/PhysRevLett.107.210501} {\bibfield  {journal}
  {\bibinfo  {journal} {Phys. Rev. Lett.}\ }\textbf {\bibinfo {volume} {107}},\
  \bibinfo {pages} {210501} (\bibinfo {year} {2011})}\BibitemShut {NoStop}%
\bibitem [{\citenamefont {Coser}\ and\ \citenamefont
  {P{\'{e}}rez-Garc{\'{i}}a}(2019)}]{Coser2019classificationof}%
  \BibitemOpen
  \bibfield  {author} {\bibinfo {author} {\bibfnamefont {A.}~\bibnamefont
  {Coser}}\ and\ \bibinfo {author} {\bibfnamefont {D.}~\bibnamefont
  {P{\'{e}}rez-Garc{\'{i}}a}},\ }\bibfield  {title} {\bibinfo {title}
  {Classification of phases for mixed states via fast dissipative evolution},\
  }\href {https://doi.org/10.22331/q-2019-08-12-174} {\bibfield  {journal}
  {\bibinfo  {journal} {{Quantum}}\ }\textbf {\bibinfo {volume} {3}},\ \bibinfo
  {pages} {174} (\bibinfo {year} {2019})}\BibitemShut {NoStop}%
\bibitem [{\citenamefont {Diehl}\ \emph {et~al.}(2008)\citenamefont {Diehl},
  \citenamefont {Micheli}, \citenamefont {Kantian}, \citenamefont {Kraus},
  \citenamefont {B{\"u}chler},\ and\ \citenamefont
  {Zoller}}]{diehl2008quantum}%
  \BibitemOpen
  \bibfield  {author} {\bibinfo {author} {\bibfnamefont {S.}~\bibnamefont
  {Diehl}}, \bibinfo {author} {\bibfnamefont {A.}~\bibnamefont {Micheli}},
  \bibinfo {author} {\bibfnamefont {A.}~\bibnamefont {Kantian}}, \bibinfo
  {author} {\bibfnamefont {B.}~\bibnamefont {Kraus}}, \bibinfo {author}
  {\bibfnamefont {H.}~\bibnamefont {B{\"u}chler}},\ and\ \bibinfo {author}
  {\bibfnamefont {P.}~\bibnamefont {Zoller}},\ }\bibfield  {title} {\bibinfo
  {title} {Quantum states and phases in driven open quantum systems with cold
  atoms},\ }\href {https://doi.org/10.1038/nphys1073} {\bibfield  {journal}
  {\bibinfo  {journal} {Nature Physics}\ }\textbf {\bibinfo {volume} {4}},\
  \bibinfo {pages} {878} (\bibinfo {year} {2008})}\BibitemShut {NoStop}%
\bibitem [{\citenamefont {Verstraete}\ \emph {et~al.}(2009)\citenamefont
  {Verstraete}, \citenamefont {Wolf},\ and\ \citenamefont
  {Ignacio~Cirac}}]{verstraete2009quantum}%
  \BibitemOpen
  \bibfield  {author} {\bibinfo {author} {\bibfnamefont {F.}~\bibnamefont
  {Verstraete}}, \bibinfo {author} {\bibfnamefont {M.~M.}\ \bibnamefont
  {Wolf}},\ and\ \bibinfo {author} {\bibfnamefont {J.}~\bibnamefont
  {Ignacio~Cirac}},\ }\bibfield  {title} {\bibinfo {title} {Quantum computation
  and quantum-state engineering driven by dissipation},\ }\href
  {https://doi.org/10.1038/nphys1342} {\bibfield  {journal} {\bibinfo
  {journal} {Nature Physics}\ }\textbf {\bibinfo {volume} {5}},\ \bibinfo
  {pages} {633} (\bibinfo {year} {2009})}\BibitemShut {NoStop}%
\bibitem [{\citenamefont {de~Groot}\ \emph {et~al.}(2022)\citenamefont
  {de~Groot}, \citenamefont {Turzillo},\ and\ \citenamefont
  {Schuch}}]{deGroot2022symmetryprotected}%
  \BibitemOpen
  \bibfield  {author} {\bibinfo {author} {\bibfnamefont {C.}~\bibnamefont
  {de~Groot}}, \bibinfo {author} {\bibfnamefont {A.}~\bibnamefont {Turzillo}},\
  and\ \bibinfo {author} {\bibfnamefont {N.}~\bibnamefont {Schuch}},\
  }\bibfield  {title} {\bibinfo {title} {Symmetry {P}rotected {T}opological
  {O}rder in {O}pen {Q}uantum {S}ystems},\ }\href
  {https://doi.org/10.22331/q-2022-11-10-856} {\bibfield  {journal} {\bibinfo
  {journal} {{Quantum}}\ }\textbf {\bibinfo {volume} {6}},\ \bibinfo {pages}
  {856} (\bibinfo {year} {2022})}\BibitemShut {NoStop}%
\bibitem [{\citenamefont {Ma}\ and\ \citenamefont {Wang}(2023)}]{Ma2023}%
  \BibitemOpen
  \bibfield  {author} {\bibinfo {author} {\bibfnamefont {R.}~\bibnamefont
  {Ma}}\ and\ \bibinfo {author} {\bibfnamefont {C.}~\bibnamefont {Wang}},\
  }\bibfield  {title} {\bibinfo {title} {Average symmetry-protected topological
  phases},\ }\href {https://doi.org/10.1103/PhysRevX.13.031016} {\bibfield
  {journal} {\bibinfo  {journal} {Phys. Rev. X}\ }\textbf {\bibinfo {volume}
  {13}},\ \bibinfo {pages} {031016} (\bibinfo {year} {2023})}\BibitemShut
  {NoStop}%
\bibitem [{\citenamefont {Fan}\ \emph {et~al.}(2024)\citenamefont {Fan},
  \citenamefont {Bao}, \citenamefont {Altman},\ and\ \citenamefont
  {Vishwanath}}]{Fan2024}%
  \BibitemOpen
  \bibfield  {author} {\bibinfo {author} {\bibfnamefont {R.}~\bibnamefont
  {Fan}}, \bibinfo {author} {\bibfnamefont {Y.}~\bibnamefont {Bao}}, \bibinfo
  {author} {\bibfnamefont {E.}~\bibnamefont {Altman}},\ and\ \bibinfo {author}
  {\bibfnamefont {A.}~\bibnamefont {Vishwanath}},\ }\bibfield  {title}
  {\bibinfo {title} {Diagnostics of mixed-state topological order and breakdown
  of quantum memory},\ }\href {https://doi.org/10.1103/PRXQuantum.5.020343}
  {\bibfield  {journal} {\bibinfo  {journal} {PRX Quantum}\ }\textbf {\bibinfo
  {volume} {5}},\ \bibinfo {pages} {020343} (\bibinfo {year}
  {2024})}\BibitemShut {NoStop}%
\bibitem [{\citenamefont {Bao}\ \emph {et~al.}(2026)\citenamefont {Bao},
  \citenamefont {Fan}, \citenamefont {Vishwanath},\ and\ \citenamefont
  {Altman}}]{bao2023mixedstatetopologicalordererrorfield}%
  \BibitemOpen
  \bibfield  {author} {\bibinfo {author} {\bibfnamefont {Y.}~\bibnamefont
  {Bao}}, \bibinfo {author} {\bibfnamefont {R.}~\bibnamefont {Fan}}, \bibinfo
  {author} {\bibfnamefont {A.}~\bibnamefont {Vishwanath}},\ and\ \bibinfo
  {author} {\bibfnamefont {E.}~\bibnamefont {Altman}},\ }\bibfield  {title}
  {\bibinfo {title} {Mixed-state topological order and the errorfield double
  formulation of decoherence-induced transitions},\ }\href
  {https://doi.org/10.1103/6f98-tvb8} {\bibfield  {journal} {\bibinfo
  {journal} {Phys. Rev. Lett.}\ }\textbf {\bibinfo {volume} {136}},\ \bibinfo
  {pages} {220402} (\bibinfo {year} {2026})},\ \Eprint
  {https://arxiv.org/abs/2301.05687} {arXiv:2301.05687 [quant-ph]} \BibitemShut
  {NoStop}%
\bibitem [{\citenamefont {Lee}\ \emph {et~al.}(2023)\citenamefont {Lee},
  \citenamefont {Jian},\ and\ \citenamefont {Xu}}]{Lee2023}%
  \BibitemOpen
  \bibfield  {author} {\bibinfo {author} {\bibfnamefont {J.~Y.}\ \bibnamefont
  {Lee}}, \bibinfo {author} {\bibfnamefont {C.-M.}\ \bibnamefont {Jian}},\ and\
  \bibinfo {author} {\bibfnamefont {C.}~\bibnamefont {Xu}},\ }\bibfield
  {title} {\bibinfo {title} {Quantum criticality under decoherence or weak
  measurement},\ }\href {https://doi.org/10.1103/PRXQuantum.4.030317}
  {\bibfield  {journal} {\bibinfo  {journal} {PRX Quantum}\ }\textbf {\bibinfo
  {volume} {4}},\ \bibinfo {pages} {030317} (\bibinfo {year}
  {2023})}\BibitemShut {NoStop}%
\bibitem [{\citenamefont {Ma}\ \emph {et~al.}(2025)\citenamefont {Ma},
  \citenamefont {Zhang}, \citenamefont {Bi}, \citenamefont {Cheng},\ and\
  \citenamefont {Wang}}]{ma2024topologicalphasesaveragesymmetries}%
  \BibitemOpen
  \bibfield  {author} {\bibinfo {author} {\bibfnamefont {R.}~\bibnamefont
  {Ma}}, \bibinfo {author} {\bibfnamefont {J.-H.}\ \bibnamefont {Zhang}},
  \bibinfo {author} {\bibfnamefont {Z.}~\bibnamefont {Bi}}, \bibinfo {author}
  {\bibfnamefont {M.}~\bibnamefont {Cheng}},\ and\ \bibinfo {author}
  {\bibfnamefont {C.}~\bibnamefont {Wang}},\ }\bibfield  {title} {\bibinfo
  {title} {Topological phases with average symmetries: the decohered, the
  disordered, and the intrinsic},\ }\href
  {https://doi.org/10.1103/PhysRevX.15.021062} {\bibfield  {journal} {\bibinfo
  {journal} {Phys. Rev. X}\ }\textbf {\bibinfo {volume} {15}},\ \bibinfo
  {pages} {021062} (\bibinfo {year} {2025})},\ \Eprint
  {https://arxiv.org/abs/2305.16399} {arXiv:2305.16399 [cond-mat.str-el]}
  \BibitemShut {NoStop}%
\bibitem [{\citenamefont {Chen}\ \emph {et~al.}(2010)\citenamefont {Chen},
  \citenamefont {Gu},\ and\ \citenamefont {Wen}}]{Chen2010}%
  \BibitemOpen
  \bibfield  {author} {\bibinfo {author} {\bibfnamefont {X.}~\bibnamefont
  {Chen}}, \bibinfo {author} {\bibfnamefont {Z.-C.}\ \bibnamefont {Gu}},\ and\
  \bibinfo {author} {\bibfnamefont {X.-G.}\ \bibnamefont {Wen}},\ }\bibfield
  {title} {\bibinfo {title} {Local unitary transformation, long-range quantum
  entanglement, wave function renormalization, and topological order},\ }\href
  {https://doi.org/10.1103/PhysRevB.82.155138} {\bibfield  {journal} {\bibinfo
  {journal} {Phys. Rev. B}\ }\textbf {\bibinfo {volume} {82}},\ \bibinfo
  {pages} {155138} (\bibinfo {year} {2010})}\BibitemShut {NoStop}%
\bibitem [{\citenamefont {Kitaev}(2003)}]{kitaev2003fault}%
  \BibitemOpen
  \bibfield  {author} {\bibinfo {author} {\bibfnamefont {A.~Y.}\ \bibnamefont
  {Kitaev}},\ }\bibfield  {title} {\bibinfo {title} {Fault-tolerant quantum
  computation by anyons},\ }\href
  {https://doi.org/10.1016/S0003-4916(02)00018-0} {\bibfield  {journal}
  {\bibinfo  {journal} {Annals of Physics}\ }\textbf {\bibinfo {volume}
  {303}},\ \bibinfo {pages} {2} (\bibinfo {year} {2003})}\BibitemShut {NoStop}%
\bibitem [{\citenamefont {Sang}\ and\ \citenamefont
  {Hsieh}(2025)}]{sang2024stabilitymixedstatequantumphases}%
  \BibitemOpen
  \bibfield  {author} {\bibinfo {author} {\bibfnamefont {S.}~\bibnamefont
  {Sang}}\ and\ \bibinfo {author} {\bibfnamefont {T.~H.}\ \bibnamefont
  {Hsieh}},\ }\bibfield  {title} {\bibinfo {title} {Stability of mixed-state
  quantum phases via finite {M}arkov length},\ }\href
  {https://doi.org/10.1103/PhysRevLett.134.070403} {\bibfield  {journal}
  {\bibinfo  {journal} {Phys. Rev. Lett.}\ }\textbf {\bibinfo {volume} {134}},\
  \bibinfo {pages} {070403} (\bibinfo {year} {2025})},\ \Eprint
  {https://arxiv.org/abs/2404.07251} {arXiv:2404.07251 [quant-ph]} \BibitemShut
  {NoStop}%
\bibitem [{\citenamefont {Lu}\ \emph {et~al.}(2020)\citenamefont {Lu},
  \citenamefont {Hsieh},\ and\ \citenamefont {Grover}}]{Lu2020}%
  \BibitemOpen
  \bibfield  {author} {\bibinfo {author} {\bibfnamefont {T.-C.}\ \bibnamefont
  {Lu}}, \bibinfo {author} {\bibfnamefont {T.~H.}\ \bibnamefont {Hsieh}},\ and\
  \bibinfo {author} {\bibfnamefont {T.}~\bibnamefont {Grover}},\ }\bibfield
  {title} {\bibinfo {title} {Detecting topological order at finite temperature
  using entanglement negativity},\ }\href
  {https://doi.org/10.1103/PhysRevLett.125.116801} {\bibfield  {journal}
  {\bibinfo  {journal} {Phys. Rev. Lett.}\ }\textbf {\bibinfo {volume} {125}},\
  \bibinfo {pages} {116801} (\bibinfo {year} {2020})}\BibitemShut {NoStop}%
\bibitem [{\citenamefont {Wang}\ \emph {et~al.}(2025)\citenamefont {Wang},
  \citenamefont {Song}, \citenamefont {Meng},\ and\ \citenamefont
  {Grover}}]{wang2024analogtopologicalentanglemententropy}%
  \BibitemOpen
  \bibfield  {author} {\bibinfo {author} {\bibfnamefont {T.-T.}\ \bibnamefont
  {Wang}}, \bibinfo {author} {\bibfnamefont {M.}~\bibnamefont {Song}}, \bibinfo
  {author} {\bibfnamefont {Z.~Y.}\ \bibnamefont {Meng}},\ and\ \bibinfo
  {author} {\bibfnamefont {T.}~\bibnamefont {Grover}},\ }\bibfield  {title}
  {\bibinfo {title} {An analog of topological entanglement entropy for mixed
  states},\ }\href {https://doi.org/10.1103/PRXQuantum.6.010358} {\bibfield
  {journal} {\bibinfo  {journal} {PRX Quantum}\ }\textbf {\bibinfo {volume}
  {6}},\ \bibinfo {pages} {010358} (\bibinfo {year} {2025})},\ \Eprint
  {https://arxiv.org/abs/2407.20500} {arXiv:2407.20500 [quant-ph]} \BibitemShut
  {NoStop}%
\bibitem [{\citenamefont {Kitaev}\ and\ \citenamefont
  {Preskill}(2006)}]{kitaev2006topological}%
  \BibitemOpen
  \bibfield  {author} {\bibinfo {author} {\bibfnamefont {A.}~\bibnamefont
  {Kitaev}}\ and\ \bibinfo {author} {\bibfnamefont {J.}~\bibnamefont
  {Preskill}},\ }\bibfield  {title} {\bibinfo {title} {Topological entanglement
  entropy},\ }\href {https://doi.org/10.1103/PhysRevLett.96.110404} {\bibfield
  {journal} {\bibinfo  {journal} {Phys. Rev. Lett.}\ }\textbf {\bibinfo
  {volume} {96}},\ \bibinfo {pages} {110404} (\bibinfo {year}
  {2006})}\BibitemShut {NoStop}%
\bibitem [{\citenamefont {Levin}\ and\ \citenamefont
  {Wen}(2006)}]{levin2006detecting}%
  \BibitemOpen
  \bibfield  {author} {\bibinfo {author} {\bibfnamefont {M.}~\bibnamefont
  {Levin}}\ and\ \bibinfo {author} {\bibfnamefont {X.-G.}\ \bibnamefont
  {Wen}},\ }\bibfield  {title} {\bibinfo {title} {Detecting topological order
  in a ground state wave function},\ }\href
  {https://doi.org/10.1103/PhysRevLett.96.110405} {\bibfield  {journal}
  {\bibinfo  {journal} {Phys. Rev. Lett.}\ }\textbf {\bibinfo {volume} {96}},\
  \bibinfo {pages} {110405} (\bibinfo {year} {2006})}\BibitemShut {NoStop}%
\bibitem [{\citenamefont {Zou}\ and\ \citenamefont {Haah}(2016)}]{Zou2016}%
  \BibitemOpen
  \bibfield  {author} {\bibinfo {author} {\bibfnamefont {L.}~\bibnamefont
  {Zou}}\ and\ \bibinfo {author} {\bibfnamefont {J.}~\bibnamefont {Haah}},\
  }\bibfield  {title} {\bibinfo {title} {Spurious long-range entanglement and
  replica correlation length},\ }\href
  {https://doi.org/10.1103/PhysRevB.94.075151} {\bibfield  {journal} {\bibinfo
  {journal} {Phys. Rev. B}\ }\textbf {\bibinfo {volume} {94}},\ \bibinfo
  {pages} {075151} (\bibinfo {year} {2016})}\BibitemShut {NoStop}%
\bibitem [{\citenamefont {Kim}\ \emph {et~al.}(2023)\citenamefont {Kim},
  \citenamefont {Levin}, \citenamefont {Lin}, \citenamefont {Ranard},\ and\
  \citenamefont {Shi}}]{Kim2023}%
  \BibitemOpen
  \bibfield  {author} {\bibinfo {author} {\bibfnamefont {I.~H.}\ \bibnamefont
  {Kim}}, \bibinfo {author} {\bibfnamefont {M.}~\bibnamefont {Levin}}, \bibinfo
  {author} {\bibfnamefont {T.-C.}\ \bibnamefont {Lin}}, \bibinfo {author}
  {\bibfnamefont {D.}~\bibnamefont {Ranard}},\ and\ \bibinfo {author}
  {\bibfnamefont {B.}~\bibnamefont {Shi}},\ }\bibfield  {title} {\bibinfo
  {title} {Universal lower bound on topological entanglement entropy},\ }\href
  {https://doi.org/10.1103/PhysRevLett.131.166601} {\bibfield  {journal}
  {\bibinfo  {journal} {Phys. Rev. Lett.}\ }\textbf {\bibinfo {volume} {131}},\
  \bibinfo {pages} {166601} (\bibinfo {year} {2023})}\BibitemShut {NoStop}%
\bibitem [{\citenamefont
  {Levin}(2024)}]{levin2024physicalprooftopologicalentanglement}%
  \BibitemOpen
  \bibfield  {author} {\bibinfo {author} {\bibfnamefont {M.}~\bibnamefont
  {Levin}},\ }\bibfield  {title} {\bibinfo {title} {Physical proof of the
  topological entanglement entropy inequality},\ }\href
  {https://doi.org/10.1103/PhysRevB.110.165154} {\bibfield  {journal} {\bibinfo
   {journal} {Phys. Rev. B}\ }\textbf {\bibinfo {volume} {110}},\ \bibinfo
  {pages} {165154} (\bibinfo {year} {2024})},\ \Eprint
  {https://arxiv.org/abs/2408.04592} {arXiv:2408.04592 [quant-ph]} \BibitemShut
  {NoStop}%
\bibitem [{\citenamefont {Kim}\ \emph {et~al.}(2022)\citenamefont {Kim},
  \citenamefont {Shi}, \citenamefont {Kato},\ and\ \citenamefont
  {Albert}}]{Kim2022}%
  \BibitemOpen
  \bibfield  {author} {\bibinfo {author} {\bibfnamefont {I.~H.}\ \bibnamefont
  {Kim}}, \bibinfo {author} {\bibfnamefont {B.}~\bibnamefont {Shi}}, \bibinfo
  {author} {\bibfnamefont {K.}~\bibnamefont {Kato}},\ and\ \bibinfo {author}
  {\bibfnamefont {V.~V.}\ \bibnamefont {Albert}},\ }\bibfield  {title}
  {\bibinfo {title} {Chiral central charge from a single bulk wave function},\
  }\href {https://doi.org/10.1103/PhysRevLett.128.176402} {\bibfield  {journal}
  {\bibinfo  {journal} {Phys. Rev. Lett.}\ }\textbf {\bibinfo {volume} {128}},\
  \bibinfo {pages} {176402} (\bibinfo {year} {2022})}\BibitemShut {NoStop}%
\bibitem [{\citenamefont {Gass}\ and\ \citenamefont
  {Levin}(2024)}]{gass2024manybodysystemsspuriousmodular}%
  \BibitemOpen
  \bibfield  {author} {\bibinfo {author} {\bibfnamefont {J.}~\bibnamefont
  {Gass}}\ and\ \bibinfo {author} {\bibfnamefont {M.}~\bibnamefont {Levin}},\
  }\bibfield  {title} {\bibinfo {title} {Many-body systems with spurious
  modular commutators},\ }\href
  {https://doi.org/10.1103/PhysRevLett.133.256604} {\bibfield  {journal}
  {\bibinfo  {journal} {Phys. Rev. Lett.}\ }\textbf {\bibinfo {volume} {133}},\
  \bibinfo {pages} {256604} (\bibinfo {year} {2024})},\ \Eprint
  {https://arxiv.org/abs/2405.15892} {arXiv:2405.15892 [quant-ph]} \BibitemShut
  {NoStop}%
\bibitem [{\citenamefont {Sang}\ \emph {et~al.}(2026)\citenamefont {Sang},
  \citenamefont {Lessa}, \citenamefont {Mong}, \citenamefont {Grover},
  \citenamefont {Wang},\ and\ \citenamefont
  {Hsieh}}]{sang2025localreversibility}%
  \BibitemOpen
  \bibfield  {author} {\bibinfo {author} {\bibfnamefont {S.}~\bibnamefont
  {Sang}}, \bibinfo {author} {\bibfnamefont {L.~A.}\ \bibnamefont {Lessa}},
  \bibinfo {author} {\bibfnamefont {R.~S.~K.}\ \bibnamefont {Mong}}, \bibinfo
  {author} {\bibfnamefont {T.}~\bibnamefont {Grover}}, \bibinfo {author}
  {\bibfnamefont {C.}~\bibnamefont {Wang}},\ and\ \bibinfo {author}
  {\bibfnamefont {T.~H.}\ \bibnamefont {Hsieh}},\ }\bibfield  {title} {\bibinfo
  {title} {Mixed-state phases from local reversibility},\ }\href
  {https://doi.org/10.1103/1kr5-jlcb} {\bibfield  {journal} {\bibinfo
  {journal} {Phys. Rev. X}\ }\textbf {\bibinfo {volume} {16}},\ \bibinfo
  {pages} {041014} (\bibinfo {year} {2026})},\ \Eprint
  {https://arxiv.org/abs/2507.02292} {arXiv:2507.02292 [quant-ph]} \BibitemShut
  {NoStop}%
\bibitem [{\citenamefont {Zhang}\ \emph {et~al.}(2025)\citenamefont {Zhang},
  \citenamefont {Xu}, \citenamefont {Zhang}, \citenamefont {Xu}, \citenamefont
  {Bi},\ and\ \citenamefont
  {Luo}}]{zhang2024strongtoweakspontaneousbreaking1form}%
  \BibitemOpen
  \bibfield  {author} {\bibinfo {author} {\bibfnamefont {C.}~\bibnamefont
  {Zhang}}, \bibinfo {author} {\bibfnamefont {Y.}~\bibnamefont {Xu}}, \bibinfo
  {author} {\bibfnamefont {J.-H.}\ \bibnamefont {Zhang}}, \bibinfo {author}
  {\bibfnamefont {C.}~\bibnamefont {Xu}}, \bibinfo {author} {\bibfnamefont
  {Z.}~\bibnamefont {Bi}},\ and\ \bibinfo {author} {\bibfnamefont {Z.-X.}\
  \bibnamefont {Luo}},\ }\bibfield  {title} {\bibinfo {title} {Strong-to-weak
  spontaneous breaking of 1-form symmetry and intrinsically mixed topological
  order},\ }\href {https://doi.org/10.1103/PhysRevB.111.115137} {\bibfield
  {journal} {\bibinfo  {journal} {Phys. Rev. B}\ }\textbf {\bibinfo {volume}
  {111}},\ \bibinfo {pages} {115137} (\bibinfo {year} {2025})},\ \Eprint
  {https://arxiv.org/abs/2409.17530} {arXiv:2409.17530 [quant-ph]} \BibitemShut
  {NoStop}%
\bibitem [{\citenamefont {Newsom}\ and\ \citenamefont
  {Levin}(2026)}]{newsom2026instability}%
  \BibitemOpen
  \bibfield  {author} {\bibinfo {author} {\bibfnamefont {D.~C.}\ \bibnamefont
  {Newsom}}\ and\ \bibinfo {author} {\bibfnamefont {M.}~\bibnamefont {Levin}},\
  }\href {https://arxiv.org/abs/2610.12929} {\bibinfo {title} {An instability
  of the quantum {M}arkov length}} (\bibinfo {year} {2026}),\ \Eprint
  {https://arxiv.org/abs/2610.12929} {arXiv:2610.12929} \BibitemShut {NoStop}%
\bibitem [{\citenamefont {Negari}\ \emph {et~al.}(2026)\citenamefont {Negari},
  \citenamefont {Zou},\ and\ \citenamefont {Hsieh}}]{negari2026instability}%
  \BibitemOpen
  \bibfield  {author} {\bibinfo {author} {\bibfnamefont {A.-R.}\ \bibnamefont
  {Negari}}, \bibinfo {author} {\bibfnamefont {Y.}~\bibnamefont {Zou}},\ and\
  \bibinfo {author} {\bibfnamefont {T.~H.}\ \bibnamefont {Hsieh}},\ }\href
  {https://arxiv.org/abs/2610.18983} {\bibinfo {title} {Instability of {M}arkov
  chains under infinitesimal coherent dissipation}} (\bibinfo {year} {2026}),\
  \Eprint {https://arxiv.org/abs/2610.18983} {arXiv:2610.18983 [quant-ph]}
  \BibitemShut {NoStop}%
\bibitem [{\citenamefont {Chen}\ and\ \citenamefont
  {Grover}(2026)}]{chen2026markov}%
  \BibitemOpen
  \bibfield  {author} {\bibinfo {author} {\bibfnamefont {Y.-H.}\ \bibnamefont
  {Chen}}\ and\ \bibinfo {author} {\bibfnamefont {T.}~\bibnamefont {Grover}},\
  }\href {https://arxiv.org/abs/2610.11235} {\bibinfo {title} {{M}arkov length
  can diverge in systems whose universal physics is spatially {M}arkovian}}
  (\bibinfo {year} {2026}),\ \Eprint {https://arxiv.org/abs/2610.11235}
  {arXiv:2610.11235} \BibitemShut {NoStop}%
\bibitem [{\citenamefont {Seshadreesan}\ and\ \citenamefont
  {Wilde}(2015)}]{Seshadreesan2015}%
  \BibitemOpen
  \bibfield  {author} {\bibinfo {author} {\bibfnamefont {K.~P.}\ \bibnamefont
  {Seshadreesan}}\ and\ \bibinfo {author} {\bibfnamefont {M.~M.}\ \bibnamefont
  {Wilde}},\ }\bibfield  {title} {\bibinfo {title} {Fidelity of recovery,
  squashed entanglement, and measurement recoverability},\ }\href
  {https://doi.org/10.1103/PhysRevA.92.042321} {\bibfield  {journal} {\bibinfo
  {journal} {Phys. Rev. A}\ }\textbf {\bibinfo {volume} {92}},\ \bibinfo
  {pages} {042321} (\bibinfo {year} {2015})}\BibitemShut {NoStop}%
\bibitem [{\citenamefont {Berta}\ and\ \citenamefont
  {Tomamichel}(2016)}]{berta2016fidelity}%
  \BibitemOpen
  \bibfield  {author} {\bibinfo {author} {\bibfnamefont {M.}~\bibnamefont
  {Berta}}\ and\ \bibinfo {author} {\bibfnamefont {M.}~\bibnamefont
  {Tomamichel}},\ }\bibfield  {title} {\bibinfo {title} {The fidelity of
  recovery is multiplicative},\ }\href
  {https://doi.org/10.1109/TIT.2016.2527683} {\bibfield  {journal} {\bibinfo
  {journal} {IEEE Transactions on Information Theory}\ }\textbf {\bibinfo
  {volume} {62}},\ \bibinfo {pages} {1758} (\bibinfo {year}
  {2016})}\BibitemShut {NoStop}%
\bibitem [{\citenamefont {Kim}\ \emph {et~al.}(2026)\citenamefont {Kim},
  \citenamefont {Kitaev},\ and\ \citenamefont {Ranard}}]{DraftOther}%
  \BibitemOpen
  \bibfield  {author} {\bibinfo {author} {\bibfnamefont {I.~H.}\ \bibnamefont
  {Kim}}, \bibinfo {author} {\bibfnamefont {A.}~\bibnamefont {Kitaev}},\ and\
  \bibinfo {author} {\bibfnamefont {D.}~\bibnamefont {Ranard}},\ }\href
  {https://arxiv.org/abs/2611.39255} {\bibinfo {title} {Topological phases and
  extendible states}} (\bibinfo {year} {2026}),\ \Eprint
  {https://arxiv.org/abs/2611.39255} {arXiv:2611.39255 [quant-ph]} \BibitemShut
  {NoStop}%
\bibitem [{\citenamefont {Ellison}\ and\ \citenamefont
  {Cheng}(2025)}]{ellison2024classificationmixedstatetopologicalorders}%
  \BibitemOpen
  \bibfield  {author} {\bibinfo {author} {\bibfnamefont {T.}~\bibnamefont
  {Ellison}}\ and\ \bibinfo {author} {\bibfnamefont {M.}~\bibnamefont
  {Cheng}},\ }\bibfield  {title} {\bibinfo {title} {Towards a classification of
  mixed-state topological orders in two dimensions},\ }\href
  {https://doi.org/10.1103/PRXQuantum.6.010315} {\bibfield  {journal} {\bibinfo
   {journal} {PRX Quantum}\ }\textbf {\bibinfo {volume} {6}},\ \bibinfo {pages}
  {010315} (\bibinfo {year} {2025})},\ \Eprint
  {https://arxiv.org/abs/2405.02390} {arXiv:2405.02390 [cond-mat.str-el]}
  \BibitemShut {NoStop}%
\bibitem [{Note1()}]{Note1}%
  \BibitemOpen
  \bibinfo {note} {However, the converse need not hold~\cite
  {newsom2026instability,negari2026instability,chen2026markov}.}\BibitemShut
  {Stop}%
\bibitem [{\citenamefont {Tomamichel}\ \emph {et~al.}(2010)\citenamefont
  {Tomamichel}, \citenamefont {Colbeck},\ and\ \citenamefont
  {Renner}}]{tomamichel2010duality}%
  \BibitemOpen
  \bibfield  {author} {\bibinfo {author} {\bibfnamefont {M.}~\bibnamefont
  {Tomamichel}}, \bibinfo {author} {\bibfnamefont {R.}~\bibnamefont
  {Colbeck}},\ and\ \bibinfo {author} {\bibfnamefont {R.}~\bibnamefont
  {Renner}},\ }\bibfield  {title} {\bibinfo {title} {Duality between smooth
  min- and max-entropies},\ }\href {https://doi.org/10.1109/TIT.2010.2054130}
  {\bibfield  {journal} {\bibinfo  {journal} {IEEE Trans. Inf. Theory}\
  }\textbf {\bibinfo {volume} {56}},\ \bibinfo {pages} {4674} (\bibinfo {year}
  {2010})}\BibitemShut {NoStop}%
\bibitem [{\citenamefont {Fawzi}\ and\ \citenamefont
  {Renner}(2015)}]{fawzi2015quantum}%
  \BibitemOpen
  \bibfield  {author} {\bibinfo {author} {\bibfnamefont {O.}~\bibnamefont
  {Fawzi}}\ and\ \bibinfo {author} {\bibfnamefont {R.}~\bibnamefont {Renner}},\
  }\bibfield  {title} {\bibinfo {title} {Quantum conditional mutual information
  and approximate {M}arkov chains},\ }\href
  {https://doi.org/10.1007/s00220-015-2466-x} {\bibfield  {journal} {\bibinfo
  {journal} {Communications in Mathematical Physics}\ }\textbf {\bibinfo
  {volume} {340}},\ \bibinfo {pages} {575} (\bibinfo {year}
  {2015})}\BibitemShut {NoStop}%
\bibitem [{\citenamefont {Shi}\ \emph {et~al.}(2020)\citenamefont {Shi},
  \citenamefont {Kato},\ and\ \citenamefont {Kim}}]{shi2020fusion}%
  \BibitemOpen
  \bibfield  {author} {\bibinfo {author} {\bibfnamefont {B.}~\bibnamefont
  {Shi}}, \bibinfo {author} {\bibfnamefont {K.}~\bibnamefont {Kato}},\ and\
  \bibinfo {author} {\bibfnamefont {I.~H.}\ \bibnamefont {Kim}},\ }\bibfield
  {title} {\bibinfo {title} {Fusion rules from entanglement},\ }\href
  {https://doi.org/10.1016/j.aop.2020.168164} {\bibfield  {journal} {\bibinfo
  {journal} {Annals of Physics}\ }\textbf {\bibinfo {volume} {418}},\ \bibinfo
  {pages} {168164} (\bibinfo {year} {2020})}\BibitemShut {NoStop}%
\bibitem [{\citenamefont {Petz}(1988)}]{Petz1988}%
  \BibitemOpen
  \bibfield  {author} {\bibinfo {author} {\bibfnamefont {D.}~\bibnamefont
  {Petz}},\ }\bibfield  {title} {\bibinfo {title} {{Sufficiency of channels
  over von Neumann algebras}},\ }\href {https://doi.org/10.1093/qmath/39.1.97}
  {\bibfield  {journal} {\bibinfo  {journal} {The Quarterly Journal of
  Mathematics}\ }\textbf {\bibinfo {volume} {39}},\ \bibinfo {pages} {97}
  (\bibinfo {year} {1988})}\BibitemShut {NoStop}%
\bibitem [{\citenamefont {Kitaev}(2006)}]{kitaev2006anyons}%
  \BibitemOpen
  \bibfield  {author} {\bibinfo {author} {\bibfnamefont {A.}~\bibnamefont
  {Kitaev}},\ }\bibfield  {title} {\bibinfo {title} {Anyons in an exactly
  solved model and beyond},\ }\href {https://doi.org/10.1016/j.aop.2005.10.005}
  {\bibfield  {journal} {\bibinfo  {journal} {Annals of Physics}\ }\textbf
  {\bibinfo {volume} {321}},\ \bibinfo {pages} {2} (\bibinfo {year}
  {2006})}\BibitemShut {NoStop}%
\bibitem [{\citenamefont {Sun}\ \emph {et~al.}(2026)\citenamefont {Sun},
  \citenamefont {Wang}, \citenamefont {Yang}, \citenamefont {Tantivasadakarn},\
  and\ \citenamefont {Chen}}]{sun2026non}%
  \BibitemOpen
  \bibfield  {author} {\bibinfo {author} {\bibfnamefont {M.}~\bibnamefont
  {Sun}}, \bibinfo {author} {\bibfnamefont {Z.}~\bibnamefont {Wang}}, \bibinfo
  {author} {\bibfnamefont {B.}~\bibnamefont {Yang}}, \bibinfo {author}
  {\bibfnamefont {N.}~\bibnamefont {Tantivasadakarn}},\ and\ \bibinfo {author}
  {\bibfnamefont {Y.-A.}\ \bibnamefont {Chen}},\ }\href
  {https://arxiv.org/abs/2607.21697} {\bibinfo {title} {Non-clifford quantum
  cellular automata from invertible topological quantum field theories}}
  (\bibinfo {year} {2026}),\ \Eprint {https://arxiv.org/abs/2607.21697}
  {arXiv:2607.21697 [quant-ph]} \BibitemShut {NoStop}%
\bibitem [{\citenamefont {Zhang}\ \emph {et~al.}(2026)\citenamefont {Zhang},
  \citenamefont {Li}, \citenamefont {Bi}, \citenamefont {Wei},\ and\
  \citenamefont {Song}}]{zhang2026decohering}%
  \BibitemOpen
  \bibfield  {author} {\bibinfo {author} {\bibfnamefont {S.}~\bibnamefont
  {Zhang}}, \bibinfo {author} {\bibfnamefont {L.}~\bibnamefont {Li}}, \bibinfo
  {author} {\bibfnamefont {Z.}~\bibnamefont {Bi}}, \bibinfo {author}
  {\bibfnamefont {T.-C.}\ \bibnamefont {Wei}},\ and\ \bibinfo {author}
  {\bibfnamefont {Z.}~\bibnamefont {Song}},\ }\href
  {https://arxiv.org/abs/2610.03610} {\bibinfo {title} {Decohering {K}itaev's
  sixteenfold way: A holographic approach}} (\bibinfo {year} {2026}),\ \Eprint
  {https://arxiv.org/abs/2610.03610} {arXiv:2610.03610 [cond-mat.str-el]}
  \BibitemShut {NoStop}%
\bibitem [{\citenamefont {Ogata}(2025)}]{ogata2025mixed}%
  \BibitemOpen
  \bibfield  {author} {\bibinfo {author} {\bibfnamefont {Y.}~\bibnamefont
  {Ogata}},\ }\bibfield  {title} {\bibinfo {title} {Mixed state topological
  order: operator algebraic approach},\ }\href
  {https://doi.org/10.1007/s00220-025-05475-3} {\bibfield  {journal} {\bibinfo
  {journal} {Commun. Math. Phys.}\ }\textbf {\bibinfo {volume} {406}},\
  \bibinfo {pages} {305} (\bibinfo {year} {2025})},\ \Eprint
  {https://arxiv.org/abs/2501.02398} {arXiv:2501.02398 [math-ph]} \BibitemShut
  {NoStop}%
\bibitem [{\citenamefont {Ogata}(2026)}]{ogata2026note}%
  \BibitemOpen
  \bibfield  {author} {\bibinfo {author} {\bibfnamefont {Y.}~\bibnamefont
  {Ogata}},\ }\href {https://arxiv.org/abs/2601.09909} {\bibinfo {title} {A
  note on invariants of mixed-state topological order in {2D}}} (\bibinfo
  {year} {2026}),\ \Eprint {https://arxiv.org/abs/2601.09909} {arXiv:2601.09909
  [math-ph]} \BibitemShut {NoStop}%
\bibitem [{Note2()}]{Note2}%
  \BibitemOpen
  \bibinfo {note} {The global parity constraint of anyon number always leads to
  some correlation between sites, but effect of this correlation vanishes when
  considering a finite region.}\BibitemShut {Stop}%
\bibitem [{\citenamefont {Song}\ and\ \citenamefont
  {Zhang}(2026)}]{song2026strong}%
  \BibitemOpen
  \bibfield  {author} {\bibinfo {author} {\bibfnamefont {Z.}~\bibnamefont
  {Song}}\ and\ \bibinfo {author} {\bibfnamefont {J.-H.}\ \bibnamefont
  {Zhang}},\ }\bibfield  {title} {\bibinfo {title} {Strong-to-weak spontaneous
  symmetry breaking of higher-form non-invertible symmetries in {K}itaev's
  quantum double model},\ }\bibfield  {journal} {\bibinfo  {journal} {APS Open
  Science}\ }\href {https://doi.org/10.1103/19sk-51np} {10.1103/19sk-51np}
  (\bibinfo {year} {2026}),\ \Eprint {https://arxiv.org/abs/2509.24179}
  {arXiv:2509.24179 [quant-ph]} \BibitemShut {NoStop}%
\end{thebibliography}%

\appendix

\onecolumngrid

\section{Fidelity of Recovery: Proofs}
\label{appendix:for_proofs}

Here we prove an identity for the fidelity of recovery. We shall denote the set of density matrices on a subsystem $X$ as $\mathcal{D}_X$. Recall the definition 
\begin{equation}
    F(A:C|B;E)_{\rho} = \max_{\Phi_{BE\to BC}} F(\rho_{ABC}, \mathcal{I}_A \otimes \Phi_{BE\to BC}(\rho_{ABE})),
\end{equation}
where $\Phi_{BE\to BC}: \mathcal{D}_{BE} \to \mathcal{D}_{BC}$. 

We consider two states, $\rho$ and $\rho'$, related to each other in the following way:
\begin{equation}
\begin{aligned}
    \rho' &= \mathcal{E}_{A} \otimes \mathcal{E}_B\otimes \mathcal{E}_C\otimes \mathcal{E}_E (\rho), \\
    \rho &= \mathcal{R}_{A} \otimes \mathcal{R}_B\otimes\mathcal{R}_C\otimes \mathcal{R}_E (\rho)
\end{aligned}
\end{equation}
for some channels $\mathcal{E}_X$ and $\mathcal{R}_X$, where $X\in \{A, B, C, E \}$. (The identity channel on the rest of the system is suppressed for brevity here.) We aim to prove that
\begin{equation}
    F(A:C|B;E)_{\rho} = F(A:C|B;E)_{\rho'}. \label{eq:goal_for}
\end{equation}
In order to prove Eq.~\eqref{eq:goal_for}, it suffices to prove the simpler case in which the $\mathcal{E}_X$ and $\mathcal{R}_X$ are nontrivial only for one $X\in \{A, B, C, E \}$. We prove each such case separately. 

First, we discuss the proof for the $X=A$ case. Note the following inequality
\begin{equation}
\begin{aligned}
    F(A:C|B;E)_{\rho'} &= \max_{\Phi_{BE\to BC}} F(\mathcal{E}_A(\rho_{ABC}), \mathcal{E}_A \otimes \Phi_{BE\to BC} (\rho_{ABE})) \\
    & \geq F(A:C|B;E)_{\rho},
\end{aligned}
\end{equation}
where we used the fact that fidelity is non-decreasing under application of a channel. A similar inequality can be proved in the opposite direction by instead using a channel $\mathcal{R}_A$. This proves the $X=A$ case.

For the $X=B$ case, note the following chain of reasonings.
\begin{equation}
    \begin{aligned}
        F(A:C|B;E)_{\mathcal{E}_B(\rho)} &= \max_{\Phi_{BE\to BC}} F(\mathcal{E}_B (\rho_{ABC}) , \Phi_{BE\to BC}(\mathcal{E}_B (\rho_{ABE}))) \\
        &\geq \max_{\Phi_{BE\to BC}} F(\mathcal{E}_B(\rho_{ABC}), \Phi_{BE\to BC}(\rho_{ABE})) \\
        &\geq \max_{\Phi_{BE\to BC}} F(\mathcal{E}_B(\rho_{ABC}), \mathcal{E}_B(\Phi_{BE\to BC}(\rho_{ABE}))) \\
        &\geq F(A:C|B;E)_{\rho}
    \end{aligned}
\end{equation}
In the second line, we reduced the domain of optimization to channels of the form of $\Phi_{BE\to BC} \circ \mathcal{R}_B$. The action of $\mathcal{R}_B$ on $\mathcal{E}_B(\rho_{ABE})$ is $\rho_{ABE}$, yielding the second line. In the third line, we again reduced the domain of optimization to channels of the form of $\mathcal{E}_B \circ \Phi_{BE\to BC}$. The last line uses the fact that fidelity is non-decreasing under channels. A similar inequality can be proved in the opposite direction by using a channel $\mathcal{R}_B$. This proves the $X=B$ case. 

For the $X=E$ case, the following inequality holds:
\begin{equation}
    \begin{aligned}
        F(A:C|B;E)_{\mathcal{E}_E(\rho)} &= \max_{\Phi_{BE\to BC}} F(\rho_{ABC},  \Phi_{BE\to BC}(\mathcal{E}_E(\rho_{ABE}))) \\
        &\leq F(A:C|B;E)_{\rho}.
    \end{aligned}
\end{equation}
This is because the first line is an optimization over channels of the form of $\Phi_{BE\to BC} \circ \mathcal{E}_E$, whereas the optimization in the second line is over more general channels. A similar inequality in the opposite direction can be obtained by using $\mathcal{R}_E$.

Lastly, using the logic similar to above, we obtain:
\begin{equation}
    \begin{aligned}
        F(A:C|B;E)_{\mathcal{E}_C(\rho)} &= \max_{\Phi_{BE\to BC}} F(\Phi_C(\rho_{ABC}),  \Phi_{BE\to BC}(\rho_{ABE})) \\
        &\geq \max_{\Phi_{BE\to BC}} F(\Phi_C(\rho_{ABC}),  \Phi_C ( \Phi_{BE\to BC}(\rho_{ABE}))) \\
        &\geq F(A:C|B;E)_{\rho}.
    \end{aligned}
\end{equation}
With the inequality in the opposite direction (using $\mathcal{R}_C$ instead of $\mathcal{E}_C$), we obtain the desired equality. This completes the proof of Eq.~\eqref{eq:goal_for}.

\section{Density matrices of dephased toric code} 
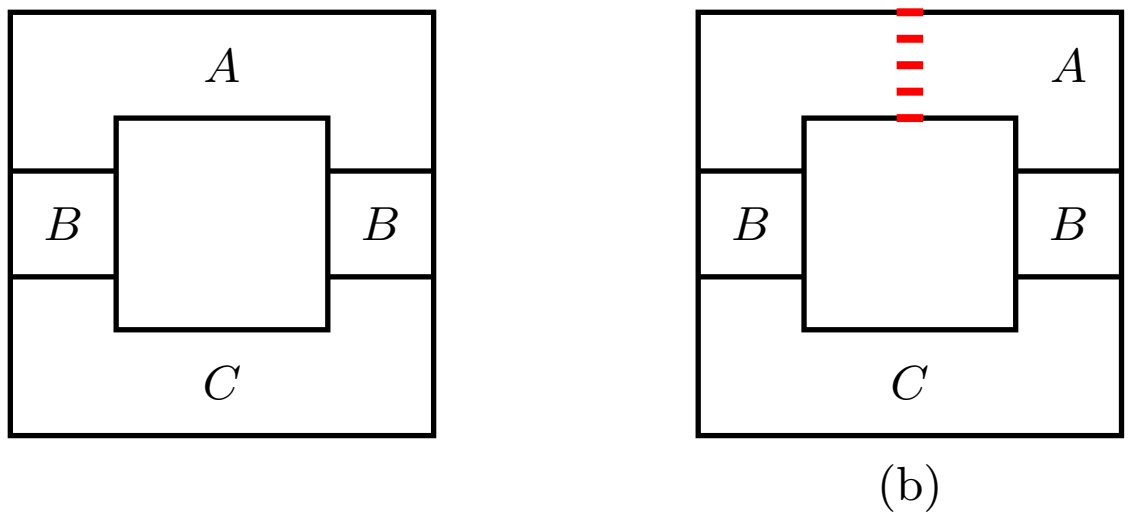
\begin{figure}[h]
    \centering
    \begin{tikzpicture}[line width=1pt, scale=0.7]
    \draw[] (-2, -2) -- ++ (4,0) -- ++ (0, 4) -- ++ (-4, 0) -- cycle;
    \draw[] (-1, -1) -- ++ (2,0) -- ++ (0, 2) -- ++ (-2, 0) -- cycle;
    \draw[] (-2, -0.5) -- ++ (1, 0);
    \draw[] (-2, 0.5) -- ++ (1, 0);
    \draw[] (1, -0.5) -- ++ (1, 0);
    \draw[] (1, 0.5) -- ++ (1, 0);

    \node[] () at (0, 1.5) {$A$};
    \node[] () at (0, -1.5) {$C$};
    \node[] () at (-1.5, 0) {$B$};
    \node[] () at (1.5, 0) {$B$};

    \begin{scope}[xshift=6.5cm]
    \draw[] (-2, -2) -- ++ (4,0) -- ++ (0, 4) -- ++ (-4, 0) -- cycle;
    \draw[] (-1, -1) -- ++ (2,0) -- ++ (0, 2) -- ++ (-2, 0) -- cycle;
    \draw[] (-2, -0.5) -- ++ (1, 0);
    \draw[] (-2, 0.5) -- ++ (1, 0);
    \draw[] (1, -0.5) -- ++ (1, 0);
    \draw[] (1, 0.5) -- ++ (1, 0);

    \begin{scope}
    
    \foreach \y in {-2, -1, 0, 1, 2}
    {
        \draw[red, line width=1.5pt] (-0.125, 1.5+\y*0.25) -- ++ (0.25,0);
    }
    \end{scope}

    \node[] () at (1.5, 1.5) {$A$};
    \node[] () at (0, -1.5) {$C$};
    \node[] () at (-1.5, 0) {$B$};
    \node[] () at (1.5, 0) {$B$};
    \node[] () at (0, -2.5) {(b)};
        
    \end{scope}
    \end{tikzpicture}
    \caption{(a) The subsystems used in the Petz map calculation. (b) Application of $X$-type string operator.}
    \label{fig:petz_setup}
\end{figure}

Here we study various properties of the reduced density matrices of the dephased toric code. We begin with the action of the Petz map. The main question concerns the nature of the following state:
\begin{equation}
    \rho_{ABC}' = \rho_{BC}^{\frac{1}{2}}\rho_B^{-\frac{1}{2}}\rho_{AB}\rho_B^{-\frac{1}{2}}\rho_{BC}^{\frac{1}{2}}
    \label{eq:petz_toric}
\end{equation}
for the subsystems in Fig.~\ref{fig:petz_setup}(a). We note that the subsystem $B$ in Fig.~\ref{fig:petz_setup}(a) is really the union of subsystem $B$ and $E$ in the main text; we removed $E$ for our notational convenience.

Because each reduced density matrix appearing on the right hand side of Eq.~\eqref{eq:petz_toric} is a linear combination of the identity matrix and products of $B_p$ within the respective regions, $\rho_{ABC}'$ is invariant under the following map:
\begin{equation}
    (\cdot) \to \frac{1}{2}(A_s(\cdot) A_s + (\cdot))
    \label{eq:decoherence_as}
\end{equation}
for any $A_s$. Therefore, $\rho_{ABC}'$ must be expressed as a linear combination of operators that commute with $A_s$. The algebra of such operators is generated by $\{B_p \}$. Thus, by evaluating the coefficients, we can determine $\rho_{ABC}'$ exactly. 

On the region $ABC$, there are two types of stabilizers generated by $\{B_p\}$: the ones associated with loops contractible within $ABC$ and the ones that are not. The product of stabilizers of the former type is satisfied by construction:
\begin{equation}
    \text{Tr}\left(\rho_{ABC}' \prod_{p} B_p^{n_p}\right)=1 \label{eq:local_stabilizer}
\end{equation}
for any $n_p \in \{0, 1 \}$.

On the other hand, the stabilizers associated with the non-contractible loop is violated in a specific way. To see why,
note that $\rho_{ABC}'$ is invariant under the string operator shown in Fig.~\ref{fig:petz_setup}(a). Denoting this string operator as $U$, it follows straightforwardly that 
\begin{equation}
    U\rho_{AB}U^{\dagger} = \rho_{AB}.
\end{equation}
Since the support of $U$ is outside of $BC$, we also get $U\rho_{ABC}'U^{\dagger} = \rho_{ABC}'.$ Consider a non-contractible stabilizer $s_{ABC}$ along the annulus $ABC$, which anticommutes with $U$. Therefore, we get
\begin{equation}
    \text{Tr}(\rho_{ABC}' s_{ABC})=0. \label{eq:nonlocal_Stabilizer}
\end{equation}

If a state commutes with $A_s$ for every $s$ and dephased completely, Eq.~\eqref{eq:local_stabilizer} and Eq.~\eqref{eq:nonlocal_Stabilizer} completely determine the state, which is
\begin{equation}
    \rho_{ABC}' = \frac{1}{2}(\rho_{ABC} + U\rho_{ABC} U^{\dagger}),
\end{equation}
which can be verified from explicit evaluation of the stabilizers. These conditions can be verified explicitly for Eq.~\eqref{eq:petz_toric}, but holds more generally as long as the same set of conditions hold. 

\section{Recoverability Index: thermal toric code states}
\label{appendix:thermal}
In this section, we compute recoverability index exactly for a class of mixed toric code states with anyon distribution being i.i.d. on different sites. The discussion is a generalization of the method in the main text. 

A toric code with classically distributed anyons can be written as:
\begin{equation}
    \rho = \sum_{\bf a=(e,m)} \Pr({\bf a})\ket{\psi_{\bf a}}\bra{\psi_{\bf a}}
\end{equation}
where ${\bf e}$ and ${\bf m}$ are 0-1 binary strings denoting $e$ part and $m$ part of an anyon configuration $\bf a$. The corresponding state $\ket{\psi_{\bf a=(e, m)}}$ satisfies $A_{s}\ket{\psi_{\bf a}}=(-1)^{e_s}\ket{\psi_{\bf a}}$ for each vertex $s$ and $B_p\ket{\psi_{\bf a}}=(-1)^{m_p}\ket{\psi_{\bf a}}$ for each plaquette $p$. $P$ can be any classical distribution satisfying the global parity constraint. 

We assume anyons on different locations are independently distributed\footnote{The global parity constraint of anyon number always leads to some correlation between sites, but effect of this correlation vanishes when considering a finite region.}, namely:
\begin{equation}
\Pr({\bf a=(e,m)}) = {\prod}_s \Pr(e_s) \cdot {\prod}_p \Pr(m_p) \label{eq:iid_anyons}
\end{equation}
We introduce the shorthand notation $p_s=\Pr(e_s=1)$ and $p_p = \Pr(m_p=1)$. On a finite annulus $ABC$ as illustrated in Fig.~\ref{fig:subsystems}(a), the reduced state can be written (up to normalization) as:
\begin{equation}
\begin{aligned}
\rho_{ABC} =& \rho'_{ABC}\cdot Q_{q_e, q_m}\\
\rho'_{ABC} :=& \prod_{s\subset ABC}\left(\frac{1}{2} + (\frac{1}{2}-p_s)A_s\right) \prod_{p\subset ABC}\left(\frac{1}{2} + (\frac{1}{2}-p_p)B_p\right)\\
Q_{q_e, q_m} :=& \left(\frac{1}{2} + (\frac{1}{2}-q_e) W_e\right) \left(\frac{1}{2} + (\frac{1}{2}-q_m) W_m\right)
\end{aligned}
\end{equation}
where $W_{e/m}$ is the minimal $e/m$-loop operator within $ABC$ and wraps around the hole within $ABCE$, while $q_{e/m}$ is the probability that $W_{e/m}$ encloses an odd number of $e/m$ anyon. $q_{e/m}$ is a simple function of probabilities $\{p_s, p_p: \text{$s/p$ enclosed by $W_{e/m}$}\}$. We notice that $\rho'_{ABC}$ satisfies $\rho_{AB}=\rho'_{AB}$ and $\rho_{BC}=\rho'_{BC}$.

Let us begin with a lower bound. Note that $F(A:C|B;E)_{\rho} \geq F(A:C|B;\varnothing)_{\rho}$. Choosing the recovery map $\Phi:B \to BC$ to be the Petz map $\Phi(\cdot) = \rho_{BC}^{\frac{1}{2}} \rho_{B}^{-\frac{1}{2}}(\cdot)\rho_{B}^{-\frac{1}{2}}\rho_{BC}^{\frac{1}{2}} $~\cite{Petz1988},  we can obtain a lower bound. One can check that the resulting state is $\rho'_{ABC}$, whose fidelity with $\rho_{ABC}$ is
\begin{equation}
\begin{aligned}
    &F(\rho_{ABC}, \rho'_{ABC}) = f(q_e, q_m) \\
    &:= (\sqrt{q_e}+\sqrt{1-q_e})^2(\sqrt{q_m}+\sqrt{1-q_m})^2/4
\end{aligned}
\end{equation}
which is a lower-bound on $F_\rho(A:C|B;E)$.

Now we derive a matching upper bound. Recall that our aim is to compute the fidelity of recovery, which involves the fidelity between the original state $\rho_{ABC}$ and the optimally recovered state $\widetilde{\rho}_{ABC} :=\mathcal{I}_A \otimes \Phi_{BE\to BC}(\rho_{ABE})$. For any channel $\Gamma$ acting on $ABC$, the post-channel fidelity $F(\Gamma\rho_{ABC}, \Gamma\tilde{\rho}_{ABC})$ gives an upper bound on $F(\rho_{ABC}, \tilde{\rho}_{ABC})$ due to the monotonicity of quantum fidelity. 

We consider the following choice of $\Gamma_{ABC\rightarrow X}$: measuring $W_e$ and $W_m$, storing outcomes $x_e, x_m$ in a classical register $X$, then tracing out $ABC$. Formally:
\begin{equation}
\begin{aligned}
    \Gamma(\sigma) &= \sum_{x_e, x_m} \Pr_\sigma(x_e, x_m) \ket{x_e, x_m}\bra{x_e, x_m}\\
    {\Pr}_\sigma(x_e, x_m) &:= \tr\left(\sigma \frac{1+(-1)^{x_e}W_e}{2}\frac{1+(-1)^{x_m}W_m}{2}\right)
\end{aligned}
\end{equation}
When $\sigma=\rho_{ABC}$, we have $\Pr(x_e, x_m) = \Pr(x_e)\Pr(x_m)$ and $\Pr(x_{e/m}=1)=q_{e/m}$. 

For $\sigma=\tilde{\rho}_{ABC}$, we now show that $\Pr(x_e, x_m)=1/4$ regardless of the choice of $\Phi$. To this end, we introduce mutually commuting unitary operators $U_e$ and $U_m$ supported on $A$, analogous to the string operator in Fig.~\ref{fig:string_upper_bound}. We notice that they satisfy $\{U_{e/m}, W_{e/m}\} = 0$ and $[U_{e/m}, \rho_{ABE}] = 0$. Therefore
\begin{equation}
\begin{aligned}
    &\tr(\Phi(\rho_{ABE})W_e) \\
    = &\tr(U_e\Phi(\rho_{ABE})U^{\dagger}_e W_e) = -\tr(\Phi(\rho_{ABE})W_e)\\
    \Rightarrow &\tr(\Phi(\rho_{ABE})W_e)=0
\end{aligned}
\end{equation}
The first equality uses the fact that $\Phi$ and $U_e$ have non-overlapping supports. Following a similar procedure, we have $ \tr(\Phi(\rho_{ABE})W_m)= \tr(\Phi(\rho_{ABE})W_e W_m)=0$. Combining with the definition of $\Pr_\sigma(x_e,x_m)$, we conclude $\Pr(x_e, x_m)=1/4$. This leads to an upper bound on the recoverability index:
\begin{equation}
    F_\rho(A:C|B;E)\leq F(\Gamma\rho, \Gamma\tilde\rho)= f(q_e, q_m)
\end{equation}
which matches the lower bound derived earlier. 

Therefore for the state $\rho$ defined in Eq.~\eqref{eq:iid_anyons} we conclude:
\begin{equation}
\begin{aligned}
    &F_\rho(A:C|B;E) 
    = f(q_e, q_m)\\
    =&\frac{1}{4}(\sqrt{q_e} + \sqrt{1-q_e})^2(\sqrt{q_m} + \sqrt{1-q_m})^2.
\end{aligned}
\end{equation}
As we recall, $q_{e/m}$ is the probability that there is a net $e/m$ anyon in the interior of the annulus $ABC$. 

We consider two special cases. 

We first consider the dephased toric code state, which is obtained by completely dephasing all qubits in a toric code.  The anyon distribution here is given by $p_s=0$ and $p_p = 1/2$ for each vertex $s$ and each plaquette $p$. Correspondingly, we have $q_e=0$ and $q_m=1/2$. This leads to $F(A:C|B;E)=1/2$, indicating that this state is not connected to a trivial state with a locally reversible finite-depth channel. 

Next we consider the thermal toric code state. In this case each vertex or plaquette holds an $e$ or $m$ anyon with a probability $p_\beta = (1+e^{2\beta})^{-1}$. The corresponding $q_e$ has the expression (the expression for $q_m$ is analogous):
\begin{equation}
\begin{aligned}
    q_{e} &= \sum_{k\text{ is odd}}^{K_e} \binom{K_e}{k} p_\beta^{k}(1-p_\beta)^{K_e-k}\\
    &= \frac{1}{2} \left[ 1 - (\tanh\beta)^{K_e} \right].
\end{aligned}
\end{equation}
where $K_e$ is the number of vertices enclosed in $W_e$, which is roughly the area of the inner hole of $ABC$. Using $(\sqrt{q}+\sqrt{1-q})^2 = 1+\sqrt{1-(\tanh\beta)^{2K}}$ for $q=\frac{1}{2}[1-(\tanh\beta)^K]$, we therefore obtain
\begin{equation}
    F(A:C|B;E)_{\rho_\beta} = \frac{1}{4}\left[1+\sqrt{1-(\tanh\beta)^{2K_e}}\right]\left[1+\sqrt{1-(\tanh\beta)^{2K_m}}\right],
\end{equation}
which yields Eq.~\eqref{eq:thermal_index} for $K_e\approx K_m\approx K$. 

It would be more instructive to look at asymptotic cases. Let the hole be an $L\times L$ square and take the limit that both $L$ and $\beta$ are large, we have the asymptotic expression 
\begin{equation}
    q_{e/m}\underset{L,\beta\rightarrow \infty}{\longrightarrow} \frac{1}{2}\left[1 - \exp\!\Bigl(-2(L e^{-\beta})^2\Bigr)\right].
\end{equation}
When $L e^{-\beta}\gg 1$, $q_{e/m}\approx\frac{1}{2}$ and $F(A:C|B;E)\approx 1$. When $L e^{-\beta}\ll 1$, we have $q_{e/m}\approx(Le^{-\beta})^2$, leading to $F(A:C|B;E)\approx\frac{1}{4}(1+4Le^{-\beta})$, indicating that the thermal toric code state retains its zero temperature topological feature at length scales below $\sim e^\beta$.

\section{Recoverability Index: stabilizer states}
In this section we derive explicit expression of recoverability index for stabilizer states. We focus on qudit stabilizer states with local Hilbert space dimension $d$, where $d$ is a prime number. 

Suppose $\rho$ is a $n$-qudit stabilizer state specified by a set of Pauli stabilizers $\mathcal{G}(\rho)=\{g_1,...,g_m\}$. By definition, $\rho$ is the maximally mixed-state within $V:=V_1\cap V_2 \cap...\cap V_m$, where $V_k$ is the $+1$ eigenspace of $g_k$. Formally, the density matrix is given by:
\begin{equation}
    \rho := e^{-S(\rho)}P_V=\prod_{g\in \mathcal{G}(\rho)}\left(\frac{1}{d}\sum_{k=0}^{d-1}g^k\right)
\end{equation}
where $P_V$ is the projector onto the subspace $V$, and $S(\rho)$ is the von-Neumann entropy of $\rho$. $S(\rho)$ has the explicit expression $S(\rho)=(n-m)\log d$.

Let $\rho$ be a stabilizer state and $\sigma$ be some arbitrary state defined on $n$ qudits. The fidelity between $\rho$ and $\sigma$ satisfies:
\begin{equation}
\begin{aligned}
  F(\rho, \sigma) 
  = \left(\tr\sqrt{\sqrt \rho \sigma \sqrt \rho}\right)^2 
  \leq e^{S(\rho)}\cdot \tr(\sqrt\rho\sigma\sqrt\rho) = e^{S(\rho)}\cdot\tr(\sigma\rho)
\end{aligned}
\end{equation}
The inequality is derived as follows: suppose eigenvalues of $\sqrt\rho\sigma\sqrt\rho$ within $\rho$'s support are $\{\lambda_1,..., \lambda_{e^{S(\rho)}}\}$, then $F(\rho, \sigma)=(\sum_i \sqrt{\lambda_i}\cdot 1)^2\leq(\sum_i\lambda_i)(\sum_i 1)=e^{S(\rho)}\sum_i\lambda_i $. The equality holds when all $\lambda$s have the same value, or equivalently ${\rho}\sigma{\rho}\propto\rho$ (remember $\rho$ is proportional to a projector). This would be satisfied when $\sigma$ is also a stabilizer state, and its stabilizer group $\mathcal{G}(\sigma)$ is contained in $\mathcal{G}(\rho)$.

We now derive recoverability index for stabilizer states. Recall that the inverse of the recoverability index is defined via maximizing a target fidelity function:
\begin{equation}
F(A:C|B;E)_\rho = \max_{\mathcal{E}_{BE\rightarrow BC}} F(\rho_{ABC}, \mathcal{E}_{BE\rightarrow BC}(\rho_{ABE})).
\end{equation}
We consider instead the problem of maximizing another target:
\begin{equation}
    \max_{\mathcal{E}_{BE\rightarrow BC}}Q(\mathcal{E}) := \max_{\mathcal{E}_{BE\rightarrow BC}}\tr(\rho_{ABC} \mathcal E_{BE\rightarrow BC}(\rho_{ABE}))
\end{equation}
As we derived above, the latter target function upper bounds the former (up to a constant factor depending on $\rho_{ABC}$ only), and the equality holds when $\mathcal{E}(\rho_{AB})$ is also a stabilizer state with stabilizer group contained in $\rho_{ABC}$'s stabilizer group. Therefore if the optimal $\mathcal E$ that maximizes the latter target function satisfies the equality condition, then it is also a solution to the former optimization problem.

For conciseness of notation we let $X=BE$ and $Y=BC$. We have:
\begin{equation}
    Q(\mathcal{E}) = \tr(\rho_{AX}\mathcal{E}(\rho_{AY})) 
    = \eqfig{1.5cm}{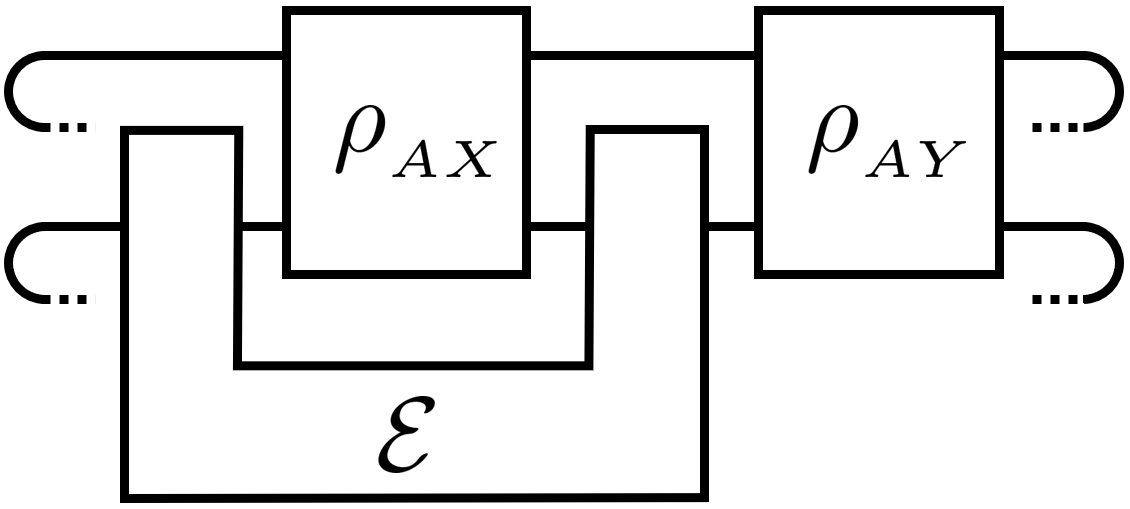} = \eqfig{2cm}{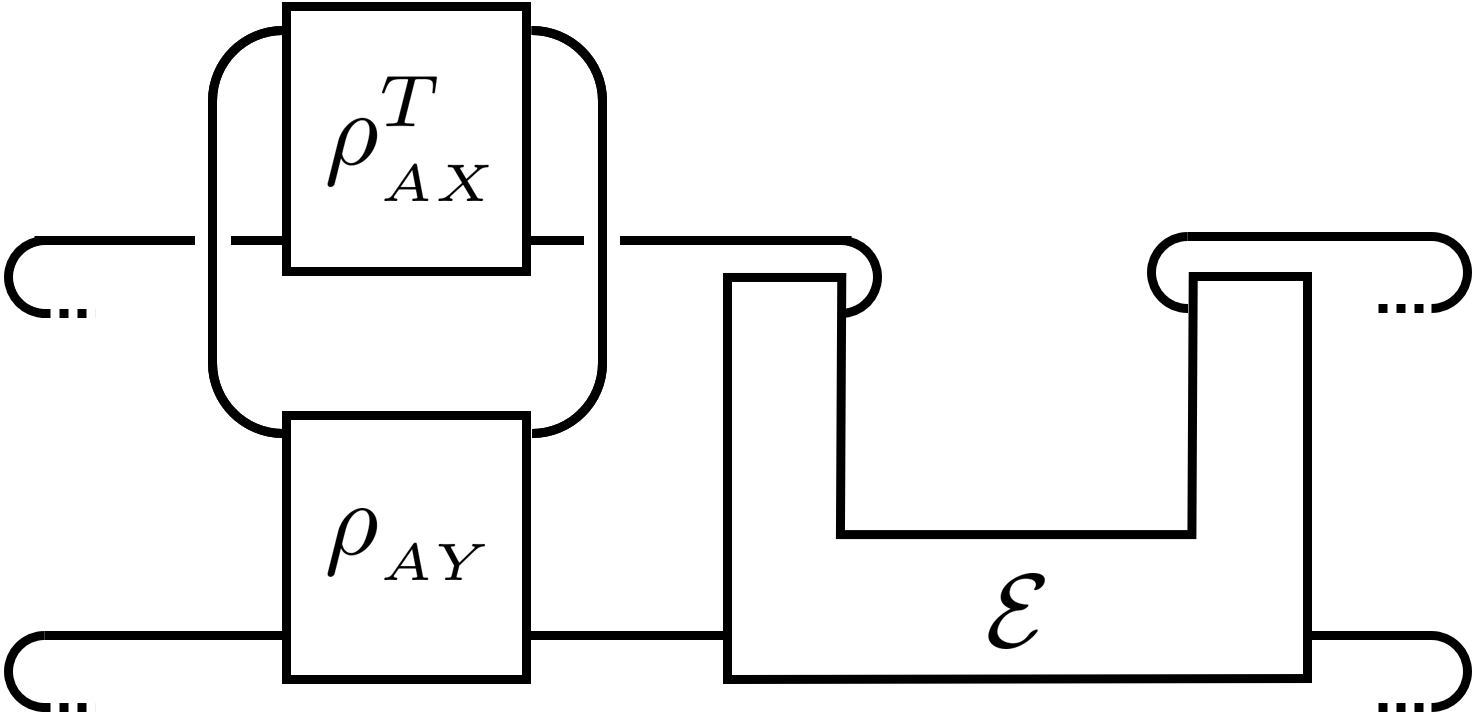} 
\end{equation}
We define two normalized mixed states supported on $X Y'$, where $Y'$ is a region with the same size as $Y$ but has no overlap with $X$:
\begin{equation}\label{eq: fused_state}
\tilde\rho=e^{S(\rho_A)}\eqfig{2cm}{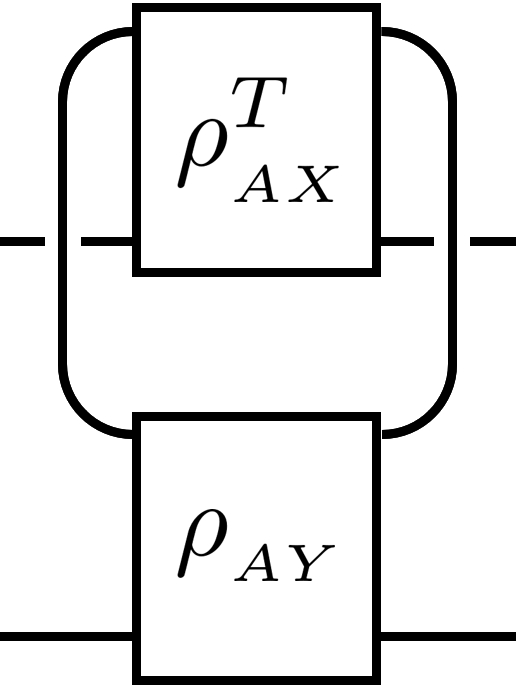}
    \quad\quad
    \sigma_{\mathcal E} = d^{-|X|} \eqfig{1.3cm}{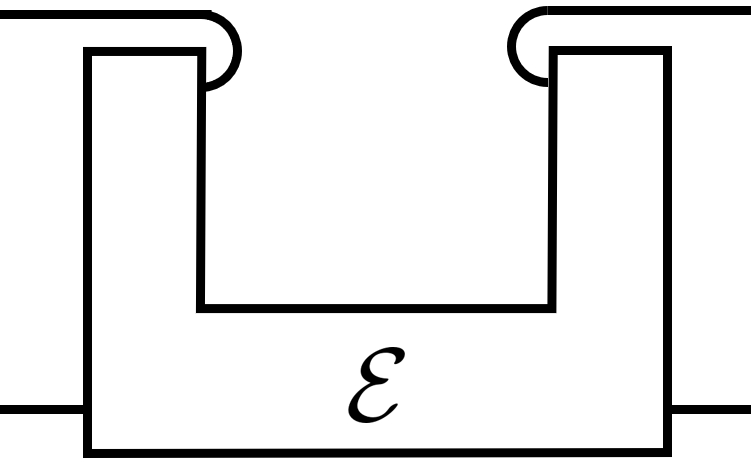}
\end{equation}
We note that $\tilde\rho$ is a stabilizer state, and $\sigma_\mathcal{E}$ is the Choi state of the channel $\mathcal E$. Therefore
\begin{equation}
    Q(\mathcal E) = d^{|X|}e^{-S(\rho_A)} \tr(\tilde\rho \sigma_{\mathcal E}).
\end{equation}
Now the goal becomes maximizing the state inner product $\tr(\tilde\rho\sigma_{\mathcal E})$ subject to the constraint that $\tr_Y\sigma_{\mathcal E} = d^{-|X|}\mathbb{I}_X$.

Stabilizer generators of $\tilde\rho$ can be chosen such that it admits a partition $\mathcal{G}(\tilde\rho) = \mathcal{G}_{X}\cup \mathcal{G}_{Y}\cup \mathcal{G}_{XY}$, and $ \mathcal{G}_{X/Y}$ forms stabilizer generators for $\tilde\rho_{X/Y}$. We now show that letting $\sigma_{\mathcal E}$ be the stabilizer state generated by $\mathcal{G}_Y\cup\mathcal{G}_{XY}$ maximizes the inner product while satisfying the constraint. 

We use $Z(\mathcal{G}(\tilde\rho))$ to denote centralizer of $\mathcal{G}(\tilde\rho)$ in the $n$-qudit Pauli group. Define the twirling channel as follows:
\begin{equation}
    \mathcal{D}[\cdot] := \frac{1}{|Z(\mathcal{G}(\tilde\rho))|}\sum_{g\in Z(\mathcal{G}(\tilde\rho))} g(\cdot)g^\dagger
\end{equation}
We notice that $\mathcal{D}$ has following properties. For any state $\sigma$:
\begin{enumerate}
    \item $\tr_Y(\sigma)\propto\mathbb{I}_X$ implies $\tr_Y(\mathcal{D}[\sigma])\propto\mathbb{I}_X$, because Pauli operators are unitary.
    \item $\tr(\tilde\rho\mathcal{D}[\sigma])=\tr(\mathcal{D}^\dagger[\tilde\rho]\sigma)=\tr(\tilde\rho\sigma)$, because $\tilde\rho$ is invariant under any $g\in Z(\mathcal{G})$.
\end{enumerate}
Therefore if $\sigma$ is optimal, $\mathcal{D}[\sigma]$ is also optimal. It suffices to consider states of the latter form.

We define a set of stabilizer states $\{\rho_{\bf s}\}$ whose stabilizers are the same as $\tilde\rho$'s up to phase factors:
\begin{equation}
    \mathcal{G}(\rho_{\bf s}) = \{e^{2\pi i\frac{s_g}{d}}g\ |\ g\in \mathcal{G}(\tilde\rho)\}
    \quad\quad
    s_g=0,1,...,d-1
\end{equation}
We claim $\mathcal{D}$'s image is within the convex hull of $\{\rho_{\bf s}\}$ . We sketch a proof of this claim. We notice that $Z(\mathcal{G}(\tilde\rho))$ is generated by $\mathcal{G}(\tilde\rho)\cup\{\bar Z_k, \bar X_k\}_{k=1,\ldots,\kappa}$, where the latter factor is a complete set of Pauli logical operators of the stabilizer code defined by $\mathcal{G}(\tilde\rho)$. Therefore we can specify a basis for the Hilbert space using joint eigenvectors of $\mathcal{G}(\tilde\rho)\cup\{\bar Z_k\}_{k}$:
\begin{equation}
    \ket{\psi_{\bf s, t}}:
    \quad 
    g\ket{\psi_{\bf s, t}}=e^{2\pi i \frac{s_g}{d}}\ket{\psi_{\bf s, t}}
    \quad
    \bar Z_k\ket{\psi_{\bf s, t}}=e^{2\pi i \frac{t_k}{d}}\ket{\psi_{\bf s, t}}
\end{equation}
To understand the image of the twirling channel $\mathcal{D}$, it suffices to consider its action on $\ket{\psi_{\bf s, t}}\bra{\psi_{\bf s', t'}}$. It is straightforward to check that:
\begin{equation}
    \mathcal{D}(\ket{\psi_{\bf s, t}}\bra{\psi_{\bf s', t'}})\propto \delta({\bf s, s'})\delta({\bf{t, t'}})\sum_{\bf t''}\ket{\psi_{\bf s, t''}}\bra{\psi_{\bf s, t''}}\propto \rho_{\bf s}
\end{equation}
which leads to:
\begin{equation}
    \mathcal{D}(\sigma) = \sum_{\bf s}\alpha_{\bf s}\rho_{\bf s}
    \quad\text{where}\quad
    \sum_{\bf s}\alpha_{\bf s}=1,\ \ \alpha_{\bf s}\geq0
\end{equation}
for any choice of $\sigma$.

The quantity we want to optimize now becomes
\begin{equation}
    \tr(\mathcal{D}(\sigma)\tilde\rho) = e^{-S(\tilde\rho)}\alpha_{\bf s= 0}
\end{equation}
because different $\rho_{\bf s}$s support on different subspaces. The constraint on $\sigma$ translates into a constraint on $\alpha$ s:
\begin{equation}
\begin{aligned}
&\mathbb{I}_X\propto\tr_Y(\mathcal{D}(\sigma)) = \sum_{{\bf s}={\bf s}_X\oplus{\bf s}_Y\oplus{\bf s}_{XY}}\alpha_{\bf s} \tr_Y\rho_{{\bf s}}\\
\Rightarrow
&\sum_{{\bf s}_{XY}, {\bf s}_Y}\alpha_{{\bf s}={\bf s}_X\oplus{\bf s}_Y\oplus{\bf s}_{XY}}
\text{ \ is independent of ${\bf s}_X$}
\end{aligned}
\end{equation}
To maximize $\alpha_{\bf 0}$ while satisfying the constraint, the optimal assignment of $\alpha_{\bf s}$ is:
\begin{equation}
    \alpha_{\bf s} = \begin{cases}
d^{-|X|}e^{S(\rho_X)} & {\bf s}_Y, {\bf s}_{XY} = {\bf 0}, {\bf 0} \\
0 & \text{else}
\end{cases}
\end{equation}
The corresponding optimal $\mathcal{D}[\sigma]$ is the stabilizer state generated by $\mathcal{G}_{XY}\cup\mathcal{G}_Y$. 

Combining all steps, we conclude the fidelity of recovery is:
\begin{equation}
\begin{aligned}
F(A:C|B;E) 
&=  \max_{\mathcal E_{X\rightarrow Y}}F(\rho_{AY}, \mathcal{E}(\rho_{AX}))\quad\quad\quad (X=BE,\ Y=BC)\\
&\leq e^{S(\rho_{AY})}\max_{\mathcal E_{X\rightarrow Y}}\tr(\rho_{AY}\mathcal{E}_{X\rightarrow Y}(\rho_{AX}))\\
&= e^{S(\rho_{AY})-S(\rho_A)}d^{|X|}\max_{\sigma: \sigma_X\propto\mathbb{I}_{X}}\tr(\tilde\rho\sigma)\\
&= e^{S(\rho_{AY})-S(\rho_A)-S(\tilde\rho)+S(\rho_X)}\\
&= e^{-I_{A:Y}(\rho)+I_{X:Y'}(\tilde\rho)}
\end{aligned}
\end{equation}
The inequality in the second line saturates to an equality because the optimal $\mathcal{E}$ is such that $\mathcal{E}(\rho_{AX})$ is a stabilizer state whose stabilizer group is contained in $\mathcal G(\rho_{AY})$. 

Since $\tilde\rho$ is determined by $\rho_{AX}$ and $\rho_{AY}$, $I_{X:Y'}(\tilde\rho)$ should be a function of $\rho_{AX}$ and $\rho_{AY}$'s stabilizers only. We now derive such an explicit expression. To this end, we need to introduce stabilizer tableau. Each Pauli operator can be written as a product of single site Pauli $Z$ and $X$s. Thus one can label each Pauli operator by its exponents, which is an element in $\mathbb{Z}_d^{2n}$:
\begin{equation}
    g \propto {\prod}_{i=1}^n Z_i^{u^X_i}X_i^{u^Z_i}
    \quad\Leftrightarrow\quad
    {\bf u}(g) = (u^X_1, u^Z_1, ..., u^X_n, u^Z_n) \in \mathbb{Z}_d^{2n}
\end{equation}
Operator multiplication on the l.h.s. is mapped to vector addition on the r.h.s.. The association is one-to-one up to a phase factor, which is unimportant when considering entanglement of stabilizer states. 
For a set of stabilizer generators $\mathcal{G}=\{g_1,...,g_m\}$, we can represent it with a $m\times 2n$ matrix (called stabilizer tableau) with the $i$-th row being ${\bf u}(g_i)$. We still use $\mathcal{G}$ to denote the stabilizer tableau representation. 

We introduce a few more notations. For $A$ being a subregion, we introduce the notation $[{\bf u}]_A$ to denote the sub-vector keeping only components within $A$. Similarly, $[M]_A$ denotes $M$'s submatrix that keeps only columns in $A$. For a matrix $A$, we use $\langle A\rangle$ to denote the vector space generated by $A$'s row vectors.

Under suitable choice of generators, stabilizer tableaux of $\rho_{AX}$ and $\rho_{AY}$ take the form:
\begin{equation}
\mathcal{G}(\rho_{AX}) = 
\begin{pmatrix}
    \boxed{\makebox[25pt][c]{$\mathcal{G}(\rho_A)$}} & 0\\
    \multicolumn{2}{c}{\boxed{\makebox[65pt][c]{$M_{AX}$}}}\\
    0& \boxed{\makebox[27pt][c]{$\mathcal{G}(\rho_X)$}}
\end{pmatrix}
\quad\quad
\mathcal{G}(\rho_{AY}) = 
\begin{pmatrix}
    \boxed{\makebox[25pt][c]{$\mathcal{G}(\rho_A)$}} & 0\\
    \multicolumn{2}{c}{\boxed{\makebox[65pt][c]{$M_{AY}$}}}\\
    0& \boxed{\makebox[27pt][c]{$\mathcal{G}(\rho_Y)$}}
\end{pmatrix}
\end{equation}

Recalling the definition of $\tilde\rho$ in Eq.~\eqref{eq: fused_state}, we notice that $\tilde\rho_Y=\rho_Y$ and $\tilde\rho_X=\rho_X$. Therefore its stabilizer tableau, in a suitably chosen basis, is of a similar form:
\begin{equation}
    \mathcal{G}(\tilde\rho) = 
\begin{pmatrix}
    \boxed{\makebox[25pt][c]{$\mathcal{G}(\rho_X)$}} & 0\\
    \multicolumn{2}{c}{\boxed{\makebox[65pt][c]{$M_{XY}$}}}\\
    0& \boxed{\makebox[27pt][c]{$\mathcal{G}(\rho_Y)$}}
\end{pmatrix}
\end{equation}
The mutual information $I_{X:Y'}(\tilde\rho)$ equals $\log d$ times $\rank M_{XY}$. (Below, we express mutual informations in units of $\log d$.) From $\tilde\rho$'s definition Eq.~\eqref{eq: fused_state}, one can see that $\langle M_{XY}\rangle$ is generated by `fusion' of vectors (stabilizers) in $\langle M_{AX}\rangle$ and $\langle M_{AY}\rangle$:
\begin{equation}
   \langle M_{XY}\rangle= \left\{ [{\bf u}]_X \oplus [{\bf v}]_Y: {\bf u}\in\langle M_{AX}\rangle, {\bf v}\in\langle M_{AY}\rangle \ \ s.t.\ \  [{\bf u}]_A - [{\bf v}]_A\in \langle\mathcal{G}(\rho_A)\rangle\right\}
\end{equation}
This leads to the following basis-independent expression of $I_{X:Y'}(\tilde\rho)$, which is correct for any choice of $\mathcal{G}(\rho_{AX})$ and $\mathcal{G}(\rho_{AY})$:
\begin{equation}
    I_{X:Y'}(\tilde\rho) = \rank[\mathcal{G}(\rho_{AX})]_A + \rank[\mathcal{G}(\rho_{AY})]_A - \rank\binom{[\mathcal{G}(\rho_{AX})]_A}{[\mathcal{G}(\rho_{AY})]_A} - \rank\mathcal{G}(\rho_{A})
\end{equation}
where the third term in the r.h.s. does not appear to correspond to any information theoretic quantity of $\rho_{ABEC}$.

It is instructive to consider the special case of $E=\varnothing$. In this case $X=B\subset Y=BC$. Therefore the second and the third terms in the equation above cancel each other, because $[\mathcal{G}(\rho_{AX})]_A$ is $[\mathcal{G}(\rho_{AY})]_A$'s submatrix. This leads to:
\begin{equation}
I_{X:Y'}(\tilde\rho) = \rank[\mathcal{G}(\rho_{AX})]_A - \rank\mathcal{G}(\rho_{A}) = I_{A:X}(\rho_{AX}),
\end{equation}
and the fidelity of recovery is:
\begin{equation}
    F(A:C|B;E=\varnothing) = e^{-I_{A:Y}(\rho)+I_{A:X}(\rho)} = e^{-I_{A:BC}(\rho)+I_{A:B}(\rho)} = e^{-I(A:C|B)_{\rho}}
\end{equation}

\section{Recoverability index: chiral Abelian models in the sixteenfold way}
\label{sec:chiral-recoverability}

We consider a mixed-state version of the semion-fermion model, which is the $\nu = 4$ case in Kitaev's sixteenfold way~\cite{kitaev2006anyons}. Following the Walker-Wang construction in Refs.~\cite{sun2026non,zhang2026decohering}, we trace out the bulk while retaining a collar of the smooth boundary, and disentangle the inward-edge qubits by a local unitary circuit. The resulting state has two qubits on each surface edge, one for each semion copy.

The anyons are labeled by $\{1,s,s',f\}$, where $s,s'$ are semions of the same chirality with trivial mutual braiding, and $f=ss'$ is a fermion. On a spherical boundary, the normalized density matrix is
\begin{equation}
\rho_{\mathrm{SF}}=4^{1-N_v}\prod_p\frac{1+\widetilde K_p^s}{2}\frac{1+\widetilde K_p^{s'}}{2},
\label{eq:sf-boundary-density}
\end{equation}
where $N_v$ is the number of surface vertices. $\widetilde K_p^s$ and $\widetilde K_p^{s'}$ are defined on a square-lattice patch by
\begin{center}
\(\widetilde K_p^s=\)
\begin{tikzpicture}[scale=0.9,baseline={([yshift=-2.5pt]current bounding box.center)}]
\path[use as bounding box] (-1.55,-1.55) rectangle (3.55,3.55);
\draw[line width=0.45pt] (-1.45,2) -- (2,2);
\draw[line width=0.45pt] (0,0) -- (3.45,0);
\draw[line width=0.45pt] (0,0) -- (0,3.45);
\draw[line width=0.45pt] (2,-1.45) -- (2,2);
\draw[blue,line width=0.65pt] (0,0) -- (2,0) -- (2,2) -- (0,2) -- cycle;
\node[blue] at (1,1) {$p$};
\coordinate (a) at (1,0);
\coordinate (b) at (1,2);
\coordinate (c) at (0,1);
\coordinate (d) at (2,1);
\coordinate (u) at (-1,2);
\coordinate (n) at (0,3);
\coordinate (r) at (3,0);
\coordinate (t) at (2,-1);
\draw[red,line width=0.55pt] (b) -- (c);
\draw[red,line width=0.55pt] (b) -- (d);
\draw[red,line width=0.55pt] (a) -- (c);
\draw[red,line width=0.55pt] (a) -- (d);
\draw[red,line width=0.55pt] (b) to[bend right=24] (u);
\draw[red,line width=0.55pt] (c) to[bend left=24] (n);
\draw[red,line width=0.55pt] (n) -- (u);
\draw[red,line width=0.55pt] (a) -- (t);
\draw[red,line width=0.55pt] (a) to[bend right=24] (r);
\draw[red,line width=0.55pt] (d) to[bend left=24] (t);
\draw[red,line width=0.55pt] (d) -- (r);
\draw[red,line width=0.55pt] (t) -- (r);
\node[fill=white,inner sep=1pt,font=\small] at (1,0) {$X_1$};
\node[fill=white,inner sep=1pt,font=\small] at (1,2) {$X_1\textcolor{red}{S_{1}^\dagger}$};
\node[fill=white,inner sep=1pt,font=\small] at (0,1) {$X_1\textcolor{red}{S_{1}^\dagger}$};
\node[fill=white,inner sep=1pt,font=\small] at (2,1) {$X_1\textcolor{red}{Z_{1}}$};
\node[fill=white,inner sep=1pt,font=\small] at (-1,2) {$\textcolor{red}{S_{1}}$};
\node[fill=white,inner sep=1pt,font=\small] at (0,3) {$\textcolor{red}{S_{1}}$};
\fill[red] (r) circle[radius=1.4pt];
\node[fill=white,inner sep=1pt,font=\small] at (2,-1) {$\textcolor{red}{Z_{1}}$};
\end{tikzpicture},
\qquad
\(\widetilde K_p^{s'}=\)
\begin{tikzpicture}[scale=0.9,baseline={([yshift=-2.5pt]current bounding box.center)}]
\path[use as bounding box] (-1.55,-1.55) rectangle (3.55,3.55);
\draw[line width=0.45pt] (-1.45,2) -- (2,2);
\draw[line width=0.45pt] (0,0) -- (3.45,0);
\draw[line width=0.45pt] (0,0) -- (0,3.45);
\draw[line width=0.45pt] (2,-1.45) -- (2,2);
\draw[blue,line width=0.65pt] (0,0) -- (2,0) -- (2,2) -- (0,2) -- cycle;
\node[blue] at (1,1) {$p$};
\coordinate (a) at (1,0);
\coordinate (b) at (1,2);
\coordinate (c) at (0,1);
\coordinate (d) at (2,1);
\coordinate (u) at (-1,2);
\coordinate (n) at (0,3);
\coordinate (r) at (3,0);
\coordinate (t) at (2,-1);
\draw[red,line width=0.55pt] (b) -- (c);
\draw[red,line width=0.55pt] (b) -- (d);
\draw[red,line width=0.55pt] (a) -- (c);
\draw[red,line width=0.55pt] (a) -- (d);
\draw[red,line width=0.55pt] (b) to[bend right=24] (u);
\draw[red,line width=0.55pt] (c) to[bend left=24] (n);
\draw[red,line width=0.55pt] (n) -- (u);
\draw[red,line width=0.55pt] (a) -- (t);
\draw[red,line width=0.55pt] (a) to[bend right=24] (r);
\draw[red,line width=0.55pt] (d) to[bend left=24] (t);
\draw[red,line width=0.55pt] (d) -- (r);
\draw[red,line width=0.55pt] (t) -- (r);
\node[fill=white,inner sep=1pt,font=\small] at (1,0) {$X_2$};
\node[fill=white,inner sep=1pt,font=\small] at (1,2) {$X_2\textcolor{red}{S_{2}^\dagger}$};
\node[fill=white,inner sep=1pt,font=\small] at (0,1) {$X_2\textcolor{red}{S_{2}^\dagger}$};
\node[fill=white,inner sep=1pt,font=\small] at (2,1) {$X_2\textcolor{red}{Z_{2}}$};
\node[fill=white,inner sep=1pt,font=\small] at (-1,2) {$\textcolor{red}{S_{2}}$};
\node[fill=white,inner sep=1pt,font=\small] at (0,3) {$\textcolor{red}{S_{2}}$};
\fill[red] (r) circle[radius=1.4pt];
\node[fill=white,inner sep=1pt,font=\small] at (2,-1) {$\textcolor{red}{Z_{2}}$};
\end{tikzpicture}.
\end{center}
The subscripts $1$ and $2$ label the $s$ and $s'$ copies, respectively. Here $S=\operatorname{diag}(1,i)$, and each red link denotes a $CZ$ gate between edge qubits of the same copy. Each $\widetilde K_p$ operator acts by first applying all the indicated diagonal phase gates, followed by the four $X$ operators on the boundary of plaquette $p$. These two types of operators satisfy $\prod_p\widetilde K_p^s=\prod_p\widetilde K_p^{s'}=I$.

The recovery calculation follows the toric-code argument in the main text, with one independent winding-loop constraint per semion copy. For a rectangular annulus made of complete plaquettes, with the hole and buffers wider than the loop dressing, the equal mixture of the four winding sectors is a product of local commuting positive operators, none of which intersects both $A$ and $C$. This mixture is therefore a quantum Markov state. Since its $AB$ and $BC$ marginals agree with those of the target, the Petz map constructed from the target marginals recovers it. The target occupies one of the four equally weighted, orthogonal sectors, giving a fidelity of $1/4$. The radial-string symmetry argument in the main text gives the matching upper bound for arbitrary recovery channels. Hence
\begin{equation}
F(A:C|B;E)_{\rho_{\mathrm{SF}}}=\frac14,\qquad \chi(\rho_{\mathrm{SF}})=4.
\label{eq:sf-recoverability-index}
\end{equation}

The same value can be obtained for the other Abelian theories in Kitaev's sixteenfold way. Each theory has four Abelian anyons, and the corresponding four-sector recovery argument gives
\begin{equation}
\chi=\sum_{a\in\mathcal C_\nu}d_a^2=4,\qquad \nu=0,2,4,\ldots,14.
\label{eq:chiral-category-dimension}
\end{equation}
These modular theories are particular examples of premodular anyon theories. The toric code corresponds to $\nu=0$.

\section{Recoverability index: non-Abelian examples}

We calculate the recoverability index of the maximally charge-decohered $G$ quantum double, with $G=S_3$ as an explicit example.

The $G$ quantum double model can be defined on a square lattice by associating each edge with the Hilbert space $\mathbb{C}[G]$. For definiteness, we take the unique ground state on a sphere.

The Hamiltonian is given as follows, 
\begin{align}
    H=-\sum_{v\in V} A_v -\sum_{p\in F} B_p,
\end{align}
where $A_v=\frac{1}{|G|}\sum_{g\in G}A_v^g$. The commuting local projectors $A_v$ and $B_p$ are defined as follows,
\begin{align}
\adjincludegraphics[width=0.3\columnwidth,valign=c]{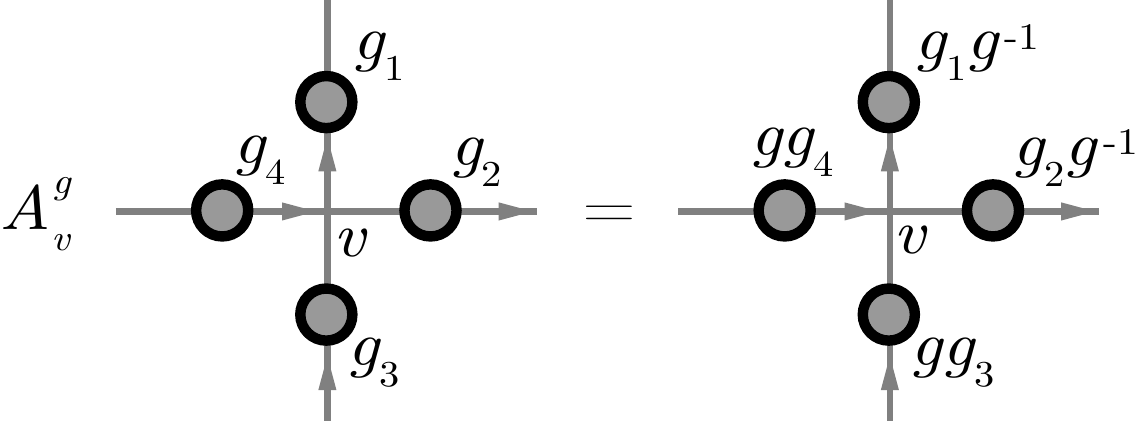}, \quad \adjincludegraphics[width=0.35\columnwidth,valign=c]{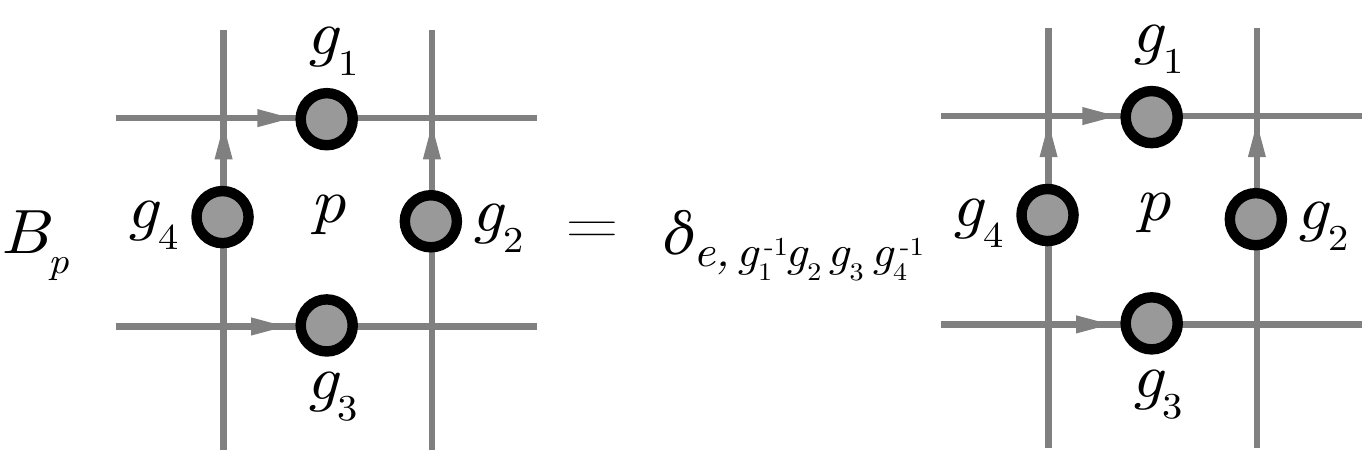}
\end{align}
The ground state $| \Psi_{QD} \rangle$ satisfies the following conditions,
\begin{align}
    A_v | \Psi_{QD} \rangle = | \Psi_{QD} \rangle, \quad B_p | \Psi_{QD} \rangle = | \Psi_{QD} \rangle.
\end{align}
The corresponding density matrix can thus be written as,
\begin{align}
    \rho = \prod_v A_v \prod_{p} B_p = | \Psi_{QD} \rangle \langle \Psi_{QD} |.
\end{align}

\begin{figure}
    \centering
    \includegraphics[width=0.75\columnwidth]{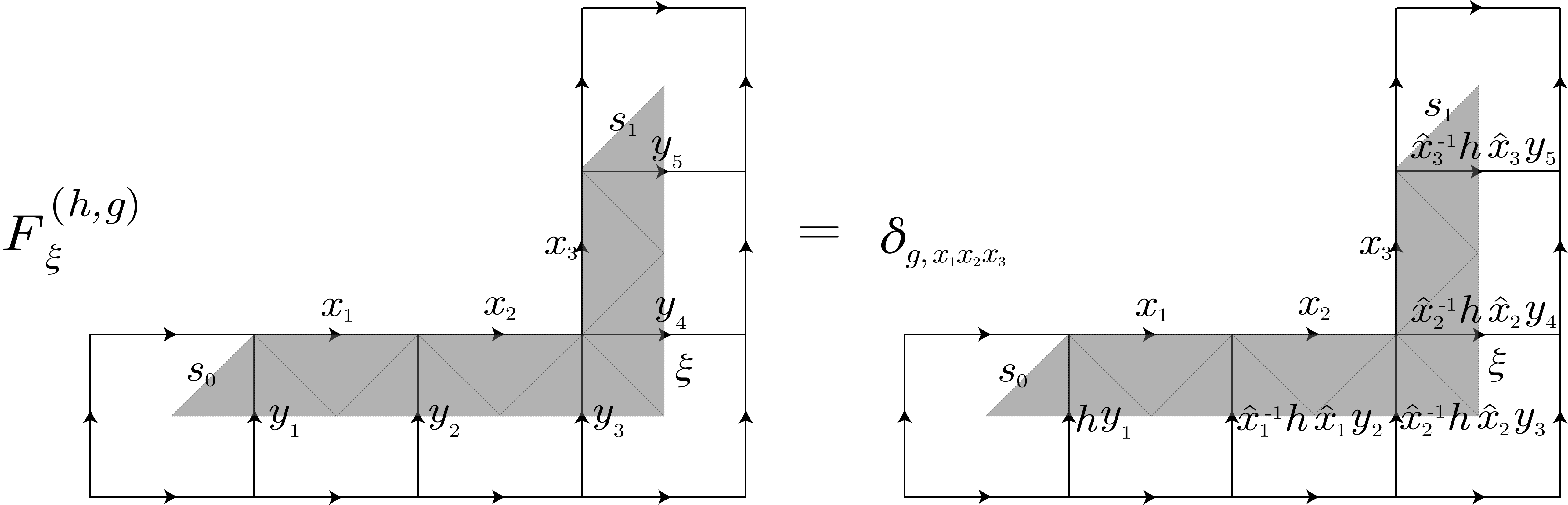}
    \caption{Ribbon $\xi$ starts from a site $s_0$ and ends at a site $s_1$. The ribbon operator $F^{(h,g)}_{\xi}$ on this ribbon is composed of some shift operators on the edges and a Kronecker delta.}
    \label{fig:Ribbon_1}
\end{figure}

The ribbon operators are defined in Fig.~\ref{fig:Ribbon_1}. For an irreducible representation $\sigma$ of $G$, the matrix-valued electric ribbon operator is
\begin{align}
    F^{\sigma}_{\xi} = \frac{d_{\sigma}}{|G|} \sum_{g \in G} \sigma(g) F^{e,g}_{\xi},
\end{align}
where $\sigma$ is a unitary irreducible representation of $G$, $d_\sigma=\dim\sigma$, and $\chi_\sigma(g)=\operatorname{Tr}\sigma(g)$.

Consider maximal charge decoherence. The decoherence channel $\mathcal N=\bigotimes_e\mathcal N_e$ is given as follows~\cite{ellison2024classificationmixedstatetopologicalorders,song2026strong},
\begin{equation}
\mathcal N_e(\rho)=\frac{1}{|G|}\sum_{\sigma\in\operatorname{Rep}(G)}d_\sigma\sum_{\alpha,\alpha'=1}^{d_\sigma}Z_{\sigma,e,\alpha\alpha'}\rho Z_{\sigma,e,\alpha\alpha'}^\dagger,
\end{equation}
where
\begin{equation}
Z_{\sigma,e,\alpha\alpha'}=\sum_{g\in G}\sigma(g)_{\alpha\alpha'}|g\rangle_e\langle g|_e.
\end{equation}

By the character identity for the regular representation,
\begin{equation}
\mathcal N_e(|g\rangle\langle h|)=\frac{1}{|G|}\sum_{\sigma\in\operatorname{Rep}(G)}d_\sigma\chi_\sigma(gh^{-1})|g\rangle\langle h|=\delta_{g,h}|g\rangle\langle h|.
\end{equation}
Thus this channel completely dephases the state in the group-element basis. We denote the resulting density matrix by $\rho_{\mathrm{cl}}=\mathcal N(\rho)$. On the sphere, all flat configurations belong to a single gauge orbit, so $\rho_{\mathrm{cl}}$ is their uniform mixture.

It is straightforward to check that the decohered density matrix has a strong 1-form $\operatorname{Rep}(G)$ symmetry. For a contractible closed ribbon $\xi$, define the quantum-dimension-normalized Wilson loop
\begin{equation}
W_\xi^\sigma=\frac{|G|}{d_\sigma^2}\operatorname{Tr}F_\xi^\sigma=\frac{\chi_\sigma(g_\xi)}{d_\sigma},
\end{equation}
where $g_\xi$ is the ordered holonomy along $\xi$, and the trace contracts the virtual representation indices of the matrix-valued ribbon in the preceding definition. Since the charge-decohered state has trivial holonomy along $\xi$, we have
\begin{equation}
W_\xi^\sigma\rho_{\mathrm{cl}}=\rho_{\mathrm{cl}}.
\end{equation}

This density matrix also has weak magnetic non-invertible 1-form symmetries. Let $C$ be a conjugacy class with representative $r_C$, and let $Z_C=\{k\in G:kr_C=r_Ck\}$ be its centralizer. Choose coset representatives $p_i$ such that $c_i=p_i r_Cp_i^{-1}$ enumerates $C$. For a contractible closed ribbon $\xi$, the quantum-dimension-normalized magnetic ribbon associated with $(C,\mathbf 1)$ has matrix elements
\begin{equation}
W_{\xi,i,i'}^C=\frac{1}{|C|}\sum_{k\in Z_C}F_\xi^{c_i^{-1},\,p_i k p_{i'}^{-1}}.
\end{equation}
The corresponding weak-symmetry action is
\begin{equation}
\widehat W_\xi^C[\rho]=|C|\sum_{i,i'=1}^{|C|}W_{\xi,i,i'}^C\rho\bigl(W_{\xi,i,i'}^C\bigr)^\dagger.
\end{equation}
The shared virtual indices are contracted between the two ribbons, giving a gauge-invariant two-sided action. The magnetic ribbon matrix elements are proportional to partial-permutation operators in the group-element basis, so this action commutes with complete group-basis dephasing. For the original quantum-double ground state, flatness and contractibility imply $W_{\xi,i,i'}^C|\Psi_{QD}\rangle=\delta_{i,i'}|\Psi_{QD}\rangle/|C|$, and hence $\widehat W_\xi^C[\rho]=\rho$. Therefore,
\begin{equation}
\widehat W_\xi^C[\rho_{\mathrm{cl}}]=\widehat W_\xi^C[\mathcal N(\rho)]=\mathcal N\!\left(\widehat W_\xi^C[\rho]\right)=\rho_{\mathrm{cl}}.
\end{equation}
For $|C|>1$, this is the weak symmetry associated with the non-invertible magnetic anyon $(C,\mathbf 1)$.

After discarding $E$, applying the Petz map from $B$ to $BC$ restores local flatness but leaves the annular holonomy unconstrained. Physically, the map reconstructs the path through $BC$ without access to the group transport through $A$, so the completed loop has a uniformly random holonomy in $G$. The target state $\rho_{\mathrm{cl},ABC}$ is supported entirely on configurations with trivial annular holonomy. This block has weight $1/|G|$ in $\rho'_{ABC}$ and, after normalization, coincides exactly with $\rho_{\mathrm{cl},ABC}$; configurations with nontrivial holonomy have orthogonal support. Only the trivial-holonomy block therefore contributes to the squared fidelity, giving
\begin{equation}
F(\rho_{\mathrm{cl},ABC},\rho'_{ABC})=\frac{1}{|G|},
\end{equation}
which gives a lower bound on the fidelity of recovery.

For the matching upper bound, the holonomy along the portion of the loop supported in $A$ remains uniform in $G$, even conditional on the input configuration on $BE$. Since dephasing the output cannot decrease its fidelity with the diagonal target, an arbitrary recovery can be treated as a stochastic map on $BE$. Such a map cannot determine this holonomy, so the recovered state has trivial holonomy around the full loop with probability $1/|G|$. The target has trivial holonomy with certainty. Monotonicity of fidelity under the corresponding measurement therefore gives the upper bound $1/|G|$.

Combining the two bounds, we obtain
\begin{equation}
F(A:C|B;E)_{\rho_{\mathrm{cl}}}=\frac{1}{|G|},\qquad \chi(\rho_{\mathrm{cl}})=|G|=\sum_{\sigma\in\operatorname{Rep}(G)}d_\sigma^2.
\end{equation}

The surviving strong electric lines form the symmetric fusion category $\operatorname{Rep}(G)$, an example of a premodular category. All its simple objects are transparent within this category, since electric charges braid trivially with one another. Its squared total quantum dimension is $\mathcal D_{\operatorname{Rep}(G)}^2=\sum_{\sigma\in\operatorname{Rep}(G)}d_\sigma^2=|G|$. The calculation above therefore establishes that the recoverability index of the maximally charge-decohered quantum double equals the squared total quantum dimension of its surviving premodular category, $\chi(\rho_{\mathrm{cl}})=\mathcal D_{\operatorname{Rep}(G)}^2$.

For $G=S_3$, the group elements are generated by $\{t,c\}$, with $t^2=c^3=1$ and $tct=c^2$. $\operatorname{Rep}(S_3)$ is a unitary fusion category whose simple objects are irreducible representations of $S_3$. We label these simple objects as $\{1,s,\pi\}$. The fusion rules are given as follows.
\begin{table}[h]
\centering
\begin{tabular}{|c|c c c|}
\hline
$\otimes$ & $\mathbf{1}$ & $s$ & ${\pi}$\\ \hline
$\mathbf{1}$ & $\mathbf{1}$ & $s$ & ${\pi}$\\ 
$s$     & $s$ & $\mathbf{1}$ &${\pi}$\\ 
${\pi}$ & ${\pi}$ & ${\pi}$ & $\mathbf{1} \oplus s \oplus {\pi}$\\ \hline
\end{tabular}
\end{table}

With $\omega=e^{2\pi i/3}$ and $\bar{\omega}=\omega^{-1}$, the two nontrivial electric ribbon operators are
\begin{align}
F^{s}_{\xi} &= \frac{1}{6} \left(F_{\xi}^{e,e} + F_{\xi}^{e,c} + F_{\xi}^{e,c^2} - F_{\xi}^{e,t} - F_{\xi}^{e,tc} - F_{\xi}^{e,tc^2}\right) \\
    F_{\xi}^{\pi} &= \frac{1}{3} \left[ \begin{pmatrix}
        1 & 0 \\
        0 & 1 
    \end{pmatrix} F_{\xi}^{e,e} + \begin{pmatrix}
        \bar{\omega} & 0 \\
        0 & \omega 
    \end{pmatrix} F_{\xi}^{e,c} + \begin{pmatrix}
        \omega & 0 \\
        0 & \bar{\omega} 
    \end{pmatrix} F_{\xi}^{e,c^2} + \begin{pmatrix}
        0 & 1 \\
        1 & 0 
    \end{pmatrix} F_{\xi}^{e,t} + \begin{pmatrix}
        0 & \omega \\
        \bar{\omega} & 0 
    \end{pmatrix} F_{\xi}^{e,tc} + \begin{pmatrix}
        0 & \bar{\omega} \\
        \omega & 0 
    \end{pmatrix} F_{\xi}^{e,tc^2}\right].
\end{align}

Using $d_1=d_s=1$, $d_\pi=2$, and $Z_{s,e}=Z_{s,e,11}$, the charge-decoherence channel becomes
\begin{equation}
\mathcal N_e(\rho)=\frac{1}{6}\left[\rho+Z_{s,e}\rho Z_{s,e}+2\sum_{\alpha,\alpha'=1}^{2}Z_{\pi,e,\alpha\alpha'}\rho Z_{\pi,e,\alpha\alpha'}^\dagger\right].
\end{equation}
The fidelity of recovery and the recoverability index are therefore
\begin{equation}
F(A:C|B;E)_{\rho_{\mathrm{cl}}}=\frac{1}{6},\qquad \chi(\rho_{\mathrm{cl}})=6.
\end{equation}

\end{document}